\pdfoutput=1
\documentclass[sigconf]{acmart}

\copyrightyear{2027}
\acmYear{2027}
\setcopyright{cc}
\setcctype{by}
\acmConference[CHI '27]{Proceedings of the 2027 CHI Conference on Human Factors in Computing Systems}{May 10--14, 2027}{Pittsburgh, PA, USA}
\acmBooktitle{Proceedings of the 2027 CHI Conference on Human Factors in Computing Systems (CHI '27), May 10--14, 2027, Pittsburgh, PA, USA}
\acmDOI{10.1145/3856830.3876803}
\acmISBN{979-8-4007-3071-9/2027/05}

\graphicspath{{figures/}{pictures/}{images/}{./}}

\usepackage{booktabs}
\usepackage{tabularx}
\usepackage{enumitem}
\setlist[itemize]{leftmargin=*}
\setlist[enumerate]{leftmargin=*,label=\arabic*.}
\usepackage[ruled,vlined]{algorithm2e}

\newcommand{\name}{Multiplexer}

\usepackage{listings}
\lstnewenvironment{promptbox}{\lstset{basicstyle=\footnotesize\ttfamily, breaklines=true, columns=fullflexible, keepspaces=true, frame=single, framerule=0.3pt, rulecolor=\color{gray}, xleftmargin=4pt, xrightmargin=4pt, aboveskip=6pt, belowskip=8pt, breakindent=0pt, postbreak=\mbox{\textcolor{gray}{$\hookrightarrow$}\space}, extendedchars=true, literate={—}{{---}}1 {→}{{$\rightarrow$}}1}}{}

\begin{document}

\title{Multiplexer: Shaping Web Agents as Standing Information Needs Evolve}

\author{Xiang Li}
\email{x247li@uwaterloo.ca}
\affiliation{%
  \institution{University of Waterloo}
  \city{Waterloo}
  \state{Ontario}
  \country{Canada}
}

\author{Yanna Lin}
\email{yanna.lin@uwaterloo.ca}
\affiliation{%
  \institution{University of Waterloo}
  \city{Waterloo}
  \state{Ontario}
  \country{Canada}
}

\author{Yun Wang}
\email{wangyun@microsoft.com}
\affiliation{%
  \institution{Microsoft Research Asia}
  \city{Beijing}
  \country{China}
}

\author{Jian Zhao}
\email{jianzhao@uwaterloo.ca}
\affiliation{%
  \institution{University of Waterloo}
  \city{Waterloo}
  \state{Ontario}
  \country{Canada}
}

\begin{abstract}
Many knowledge tasks call for standing, periodic monitoring of continuously updated web sources.
Existing monitoring tools and LLM-based agents can reduce this recurring effort by collecting information on users' behalf.
However, keeping delegated monitoring aligned with users' evolving interests remains cumbersome: users have limited support for turning judgments made while browsing into configuration changes, previewing their effects before execution, and applying relevant changes across source-specific agents.
We introduce \name{}, an agentic browser for configuring web agents on the pages they monitor.
\name{} represents each web agent with a Parametric Agent Specification (PAS), a structured instruction that specifies its monitoring behavior in six agentic tokens.
Users edit these tokens through direct manipulation, natural-language commands, or interactions with page items, and preview which items the agent covers.
A within-subjects study ($N=12$) showed that \name{} enabled more accurate and efficient configuration than a prompt-based baseline, better supporting pre-execution verification and cross-agent coordination.

\end{abstract}



\begin{teaserfigure}
  \includegraphics[width=\textwidth]{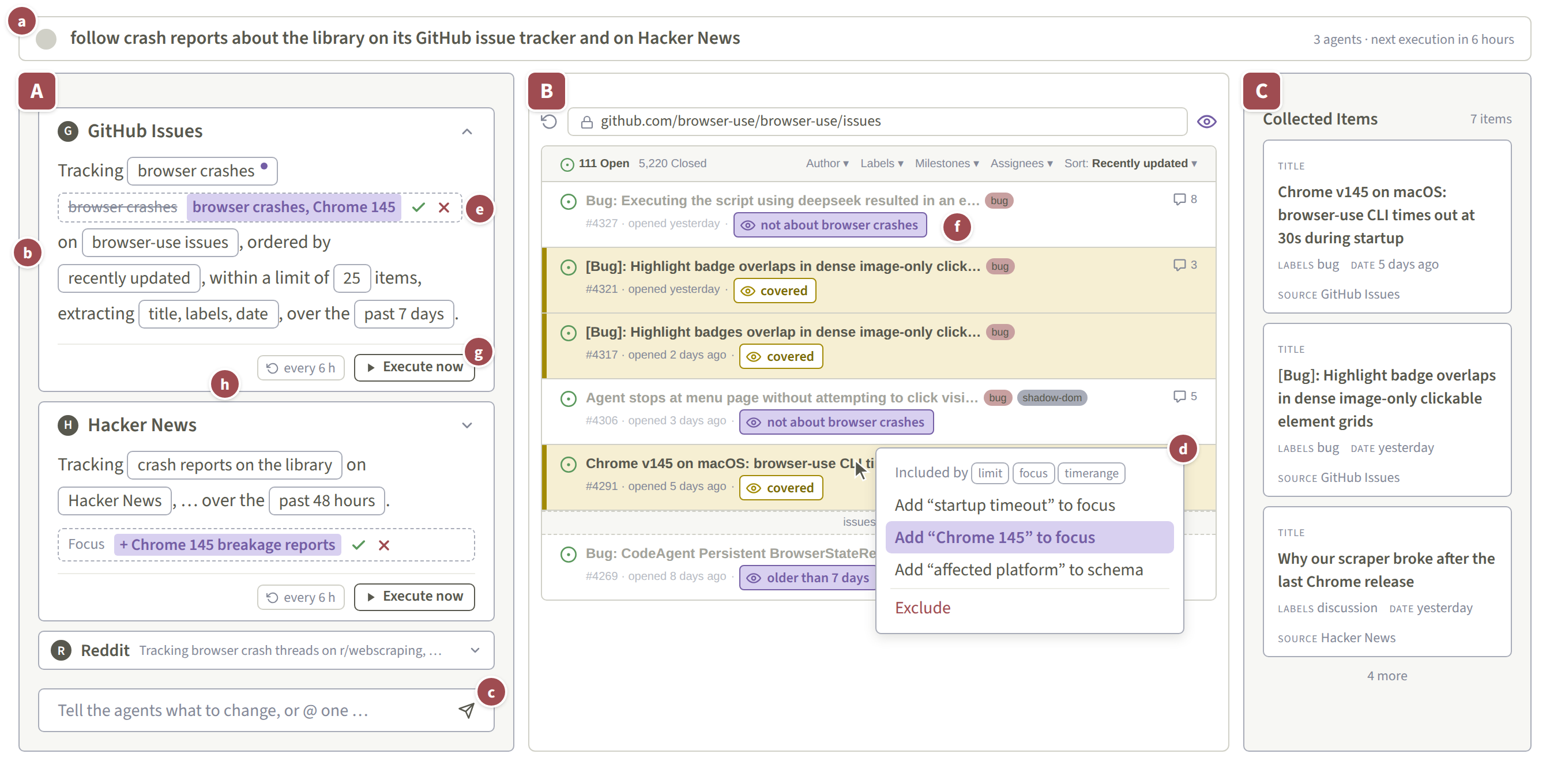}
  \caption{The interface of \name{} consists of three panels: Agent Configuration Panel (A), where users inspect and configure agents; Web Page Panel (B), where users browse monitored sources and interact with page content; and Collected Items Panel (C), which aggregates items collected across agents. For each standing objective (a), multiple source-specific agents monitor different web sources, with each agent represented by a Parametric Agent Specification (PAS) composed of six configurable tokens (b). Users can modify agent configurations through natural-language commands (c) or Smart Actions on page content (d), with proposed changes surfaced beside the affected tokens for acceptance or rejection (e). Coverage Lens previews which page items are covered or excluded by the current PAS (f). Agents can be executed immediately (g) or according to their configured intervals (h).
  }
  \Description{Annotated screenshot of the Multiplexer interface, a three-panel browser for configuring web monitoring agents. A bar across the top holds the objective text, "follow crash reports about the library on its GitHub issue tracker and on Hacker News" (a), with "3 agents, next execution in 6 hours" at the right end. The left panel (A), Agent Configuration Panel, stacks one card per agent: GitHub Issues and Hacker News expanded, Reddit collapsed. Each card renders the Parametric Agent Specification as an editable sentence whose six token values sit in boxes (b); the GitHub Issues card reads "Tracking [browser crashes] on [browser-use issues], ordered by [recently updated], within a limit of [25] items, extracting [title, labels, date], over the [past 7 days]." Directly under its focus token a proposed change shows the old value "browser crashes" struck through next to the new value "browser crashes, Chrome 145", followed by a check mark and a cross (e). Each card ends with an interval button "every 6 h" (h) and an "Execute now" button (g), and a command box spans the bottom of the panel with the placeholder "Tell the agents what to change, or @ one" (c). The center panel (B), Web Page Panel, shows the GitHub issues page for browser-use in a browser frame; issue rows carry eye-icon tags, with two tinted rows tagged "covered" and other rows tagged with the reason they are excluded, such as "not about browser crashes" or "older than 7 days" (f). A Smart Actions menu is open at the cursor over the issue "Chrome v145 on macOS" (d), listing "Included by limit, focus, timerange", then "Add startup timeout to focus", "Add Chrome 145 to focus" (highlighted), "Add affected platform to schema", and "Exclude". The right panel (C), Collected Items, reports 7 items and stacks cards showing title, labels, date, and source for items gathered from GitHub Issues and Hacker News, ending with "4 more".}
  \label{fig:teaser}
\end{teaserfigure}

\maketitle

\section{Introduction}

Many knowledge workers hold standing information needs that they pursue on the web~\cite{kellar2007monitoring, bates1989berrypicking}, repeatedly returning to the same sources to identify new information that may be relevant.
For example, 
researchers track emerging papers across multiple venues while monitoring related discussions on social media,
and product managers monitor customer feedback across app stores, forums, and support tickets.
Users meet such needs through recurring routines: they revisit the same sources, scan newly available items, and determine what matters to an ongoing concern~\cite{kellar2007monitoring}.

Many tools reduce this recurring effort.
Information filtering and recommender systems~\cite{belkin1992filtering, goldberg1992tapestry}, feeds and alerts~\cite{google2026alerts}, and webpage monitoring tools~\cite{teevan2009diffie, distill2026} detect and report new or changed content.
However, users still have to express their needs through each tool's controls and update those settings whenever their interests change.
Large language model (LLM)-based agents offer a more flexible way to specify what to monitor: users describe a monitoring goal in natural language, and the agent interprets it, inspects newly available content, determines which items are relevant~\cite{openai2025operator, openai2025tasks}, and repeats the task periodically~\cite{openai2025tasks, maldaner2026sentinelbench}.
This flexibility makes agent-based monitoring appealing for standing information needs whose criteria may be difficult to express as fixed rules or tool controls.

However, configuring LLM-based agents for standing information needs remains challenging.
Through a formative study with eight participants who routinely monitor multiple web sources for their work, we identified four major challenges in configuring these agents.
The first is to \textbf{turn habitual monitoring practices into explicit agent instructions}. 
Participants generally knew how they monitored information themselves, but found it difficult to determine what aspects of these routines needed to be stated explicitly and how to describe them in a form that could guide an agent.
The second is to \textbf{update the agent when their interests change during browsing}.
Participants often realized what they wanted only after seeing concrete examples.
To reflect such changes in the agent, they had to leave the browsing context and translate a judgment about a specific item into a more general instruction, making the configuration process cumbersome.
The third is to \textbf{verify whether a configuration change works as intended}.
After each change, participants often had to rerun the agent and inspect its outputs before they could tell whether the revision produced the desired results. Repeating this process made trial-and-error verification costly.
The fourth is to \textbf{coordinate configurations across multiple sources}.
Participants often monitored the same information need across several sources, with each source requiring its own configuration. When their monitoring interests changed, they had to determine how the change applied to each source and update the configurations separately.

To address these challenges, we draw design goals from our formative study and develop \name{}, an agentic browser for configuring agents that support standing information needs across multiple web sources.
At the core of \name{} is the \emph{Parametric Agent Specification} (PAS), an explicit and inspectable representation of an agent's monitoring behavior.
A PAS represents a monitoring routine through six named agentic tokens: \textit{source}, \textit{order}, \textit{timerange}, \textit{limit}, \textit{focus}, and \textit{schema}.
Together, these tokens specify where the agent looks, how it considers available items, which items it attends to, and what information it collects.
By making these decisions explicit and individually addressable, PAS provides a common representation through which \name{} supports specifying and reconfiguring agents, relating their configurations to monitored content, inspecting the effects of configuration changes, and coordinating related agents across sources.

As shown in \autoref{fig:teaser}, users begin by describing a standing monitoring objective in natural language.
\name{} translates the objective into a set of source-specific agents, each represented by a PAS that makes its monitoring behavior visible and editable in Agent Configuration Panel (\autoref{fig:teaser} A).
Users can directly edit individual PAS tokens for precise changes or issue natural-language (NL) commands that \name{} translates into proposed PAS changes.
When users select an agent, they can inspect the web source it monitors alongside its PAS in Web Page Panel (\autoref{fig:teaser} B).
As their monitoring interests evolve while browsing, users can right-click an encountered item to invoke \emph{Smart Actions}, which derive proposed PAS changes directly from the item that prompted them.
Through Coverage Lens, users preview which items the current PAS or a proposed change covers or excludes and which tokens cause each exclusion, verifying the configuration before execution.
When a change applies across sources, \name{} proposes corresponding PAS changes for the other source-specific agents, adapting the change to each source while letting users review every change.
Once satisfied with the configurations, users can execute the agents and review the information collected across sources in Collected Items Panel (\autoref{fig:teaser} C).

We conducted a within-subjects user study with 12 participants to evaluate the usability and effectiveness of \name{}.
The results show that \name{} enabled participants to configure standing agents more accurately and efficiently, while providing greater support for inspecting configuration effects and coordinating changes across agents.
Finally, we distill design implications and identify future opportunities for configuring agents that support standing information needs.

\section{Related Work}
\label{sec:related}

Our research is related to prior studies on tools that support standing information needs on the web and on techniques for configuring LLM-based agents.

\subsection{Supporting Standing Information Needs}
\label{sec:rw-needs}

Many knowledge workers have standing information needs that they pursue on the web, returning to the same sources repeatedly over weeks or months~\cite{kellar2007monitoring, bates1989berrypicking, adar2008revisitation}.
To keep up with such a need, users revisit these sources, scan the newly available items, and judge which ones are relevant~\cite{kellar2007monitoring, teevan2004orienteering}.

A variety of tools have been developed to reduce this recurring effort, including information filtering and recommender systems~\cite{belkin1992filtering, goldberg1992tapestry}, feeds and alerts~\cite{google2026alerts}, and webpage monitoring tools~\cite{teevan2009diffie, distill2026}.
For example, recommender systems select new items based on a user profile~\cite{belkin1992filtering}.
Alert services like Google Alerts notify users when new content matches a predefined search query~\cite{google2026alerts}, and webpage monitoring tools like Distill.io track changes to selected parts of a page~\cite{distill2026}.
These tools automate repeated checking, but typically expose general-purpose controls, such as search queries or selected page regions, that are not structured around a standing monitoring task.
Users must therefore determine how their criteria should be mapped onto and combined through these controls.

LLM-based agents offer users a more flexible way to specify monitoring needs.
Users describe monitoring goals in natural language, leaving agents to interpret these instructions and determine how to act on web content~\cite{deng2023mind2web, Zhou2023WebArenaAR, maldaner2026sentinelbench}.
For example, scheduled prompt agents return items that match a user's instructions~\cite{openai2025tasks}, while browsing agents navigate live web pages to identify and extract relevant content~\cite{openai2025operator}.
The flexibility of LLM-based agents is particularly suitable for standing information needs, whose criteria are difficult to express as fixed rules or general-purpose controls, reflecting a broader shift toward agentic media that actively adapt to users' evolving intent~\cite{wang2025agenticmedia}.

However, standing information needs often evolve as users encounter new content over time.
Users may therefore need to repeatedly revise an agent's prompt or configuration to reflect changes in what they want to monitor, and verify that these changes produce the intended behavior.
Our work addresses this challenge by representing an agent's configuration as a set of named parameters displayed alongside the web page it monitors, allowing users to edit the parameters and preview their effects in place.

\subsection{Configuring LLM-based Agents}
\label{sec:rw-config}

Users commonly configure LLM-based agents through natural-language prompts that describe their intent.
Prior studies have shown that such prompts are difficult to write and maintain~\cite{zamfirescu2023johnny, subramonyam2024gulf}.
In particular, users may refine what they consider relevant after seeing concrete examples, leading to \emph{criteria drift}~\cite{shankar2024validators}.
Free-form prompts provide little explicit structure for separating and organizing these criteria, making them difficult to inspect and revise independently.
Prior work relevant to this problem falls into three broad approaches, differing in how they structure the configuration and where users interact with it.

The first approach supports authoring and testing natural-language prompts.
For example, AI Chains and PromptChainer decompose a task into multiple prompts and expose intermediate results for inspection~\cite{wu2022aichains, wu2022promptchainer}, while ChainForge allows users to compare prompt variants side by side~\cite{arawjo2024chainforge}.
PromptMaker similarly supports prompt authoring through templates and examples~\cite{jiang2022promptmaker}.
These tools make prompts easier to write and inspect, but do not explicitly separate the criteria within a prompt into persistent configuration units that users can revise independently as their needs evolve.

The second approach structures the configuration itself into explicit parameters or objects that users can manipulate directly.
For example, trigger-action programming represents behavior as editable trigger and action fields~\cite{Ur2014PracticalTA, Ur2016TriggerAP}, while PUMICE derives parameters from users' demonstrations and explanations~\cite{Li2019PUMICEAM}.
LLM-based interfaces similarly expose behavior through widgets, prompt objects, or named principles~\cite{vaithilingam2024dynavis, shi2025brickify, masson2024directgpt, Petridis2024ConstitutionMaker}.
However, these parameters are predefined for a specific domain or generated for a single interaction, and they remain disconnected from the web page the agent reads.
Users therefore cannot tell which items on the page a parameter value includes or excludes, and cannot update a parameter by selecting an item on the page.

The third approach grounds agent configuration in interaction with the web page itself.
Scripting and demonstration-based systems allow users to specify automation by writing commands that name page elements~\cite{bolin2005chickenfoot}, or by performing actions or selecting examples on the page~\cite{leshed2008coscripter, lin2009vegemite, chasins2018rousillon}.
However, a demonstration fixes the location of the items and the fields to extract, so any change in intent requires a new demonstration.
Related mixed-initiative~\cite{horvitz1999mixed} web agents also ground interaction in the current page by suggesting next actions or queries during execution, for example, which link to open or what query to issue~\cite{huq2025cowpilot, mozannar2025magenticui, cao2026fairycursor, jiang2026orca}.
These suggestions help users guide the current task~\cite{kim2026help}, but do not revise a persistent agent configuration that governs future executions.

To address these gaps, \name{} represents each agent with PAS, a structured and persistent representation, allows users to revise it through interactions with monitored content, and supports verification by previewing which items the resulting configuration covers.

\section{Formative Study}

To understand current practices and derive design goals for agent-based web monitoring, we conducted a formative focus group with eight participants (E1--E8) who regularly monitored multiple web sources.

\subsection{Study Setup}

Participants (five men, three women; aged 23--32) included five graduate students and three early-career researchers from computer science, psychology, and design.
All monitored at least three web sources for standing needs.
They also had prior experience with agent-based monitoring and information-gathering tools, for example Manus, OpenClaw, and ChatGPT Tasks.

We conducted a 90-minute focus group in three phases.
First, participants described their current monitoring practices.
Second, participants discussed their experiences with using agents for monitoring tasks, including the difficulties they had encountered or anticipated in delegating their existing routines.
Third, participants discussed the forms of support and control they wanted over agents for these tasks.
The session was recorded and transcribed with participants' consent.
All authors independently open-coded the transcript and then collaboratively synthesized the findings, extracted participants' monitoring criteria and grouped them into recurring dimensions through thematic analysis, and derived the design goals.

\subsection{Findings}
\label{sec:findings}
All participants described monitoring standing information needs as a recurring activity combining stable routines with evolving interests.
They repeatedly returned to a familiar set of sources, reviewed newly available items, attended to recurring topics or signals, and retained a small subset of information they considered useful.
At the same time, what they considered relevant was not always fully determined in advance.
While browsing, particular items often revealed new topics, distinctions, or exceptions, leading participants to refine what they monitored in subsequent visits.
Thus, although participants' monitoring practices followed recurring patterns, the criteria guiding what they attended to and retained continued to evolve through interaction with the monitored content.

We identified a total of 43 monitoring criteria from participants' descriptions and identified six recurring dimensions across three stages (\autoref{tab:formative-tokens}): Provenance for selecting sources and item order, Attention for filtering relevant items, and Collect for retaining specific fields.
Together, these six dimensions covered 39 of the 43 criteria (90.7\%), while the remaining four involved two compound filtering conditions (E2, E6), one cross-item comparison (E4), and one multi-page workflow (E7).
This three-stage structure aligns with prior models of web monitoring and information foraging~\cite{kellar2007monitoring, pirolli2005sensemaking, marchionini1995information}.

\begin{table*}[t]
  \caption{The six recurring monitoring dimensions derived from participants' descriptions in the formative study, organized across three stages, with criterion counts, participants, and representative quotes.}
  \label{tab:formative-tokens}
  \small
  \begin{tabular}{@{}lllp{3cm}p{1.6cm}p{5.0cm}@{}}
    \toprule
    Stage & Dimension & Count & Monitoring Criteria & Participants & Representative Quote \\
    \midrule
    Provenance & Source & 8 & Which sites, trackers, or forums to revisit & E1--E8 & \textit{``I start with the repo's issues and then check the same two discussion boards.''} (E5) \\
    Provenance & Order & 4 & How items are sorted before scanning & E1, E3, E5, E7 & \textit{``On GitHub I always sort by recently updated, while on Hacker News I check the top discussions first.''} (E1) \\
    Attention & Temporal scope & 7 & How recent items should be since the last check & E1--E4, E6--E8 & \textit{``I just check the new issues every morning...''} (E3) \\
    Attention & Item count & 5 & How many items to scan before stopping & E2, E4, E5, E7, E8 & \textit{``I usually skim only the first twenty or so entries and stop there.''} (E4) \\
    Attention & Topical focus & 9 & Which topics or signals to attend to or ignore & E1--E8 & \textit{``...and skip anything that isn't about crashes.''} (E3) \\
    Collect & Retained fields & 6 & Which details to extract and keep per item & E1, E3, E4, E6--E8 & \textit{``I only copy over the title, link, and whether there is a reproducible example.''} (E6) \\
    \bottomrule
  \end{tabular}
\end{table*}

When participants considered delegating these practices to agents, however, they encountered four challenges in articulating their routines, incorporating emerging interests, verifying configuration changes, and coordinating configurations across sources.

\textbf{C1: Difficult specification of habitual monitoring routines for agents.}
Participants knew how to carry out their monitoring routines themselves, but found it difficult to describe the same routines explicitly for an agent.
Their practices relied on habitual judgments across these dimensions (\autoref{tab:formative-tokens}), for example scan order, item recency, how many items to read, and which topics to attend to.
As E3 explained, \textit{``I never thought of it as rules; I just check the new issues every morning and skip anything that isn't about crashes.''}
When configuring an agent, participants therefore had to make these tacit decisions explicit and determine which details needed to be included in the instruction.
E7 recalled, \textit{``I tried setting one up, but I didn't know what to write in the prompt. I described my whole job and it still missed things.''}
Routine action commonly carries structure that its owner does not hold as an explicit plan~\cite{suchman1987}.

\textbf{C2: Inconvenient switching between browsing and agent configuration.}
Participants frequently refined what they considered relevant while reading new items.
An encountered item often introduced a topic, distinction, or exception that they had not considered beforehand.
For example, E2 became interested in licensing only after encountering a particular post: \textit{``I didn't know I cared about it until that post showed up.''}
Reflecting such realizations in the agent required either interrupting browsing to revise its configuration or postponing the revision until later.
The latter required participants to remember and generalize what they had encountered, and deferred changes were often forgotten or abandoned.
Thus, interests that emerged naturally while browsing were cumbersome to incorporate into the agent configuration.

\textbf{C3: Costly trial-and-error to verify configuration changes.}
Participants found it difficult to assess whether a prompt revision changed the agent's behavior as intended.
Because the revised prompt itself provided little indication of which items the agent would collect, they typically executed the agent, inspected its outputs, and revised the prompt again when the results did not match their expectations.
As E4 explained, \textit{``I couldn't tell what it was going to grab; I only found out when the results came in.''}
E1 counted \textit{``three or four tries: change the wording, run it, see what comes back, change it again.''}
This trial-and-error made verification costly and sometimes led participants to stop before reaching the results they wanted.
E8 recalled, \textit{``I ran it twice, saw it was still off, and decided it was close enough.''}

\textbf{C4: Difficult coordination across source-specific configurations.}
Participants often monitored the same underlying need across sources that differed in how quickly new items appeared, in the terms in which a topic was discussed, and in the information each item carried.
As a result, participants could not always reuse one configuration and had to adapt it to each source.
When a monitoring criterion changed, participants then had to determine how the change applied to each source and revise the configurations separately.
As E5 recalled, \textit{``when I changed my mind about one, I went around updating the rest by hand.''}

\subsection{Design Goals}

Based on the findings in \S\ref{sec:findings}, we derive four design goals for \name{}.

\textbf{DG1: Scaffold the specification of habitual monitoring routines.}
The tool should help users articulate their habitual monitoring practices as explicit agent specifications (\textbf{C1}).
Specifically, it should organize an agent's configuration around the six recurring dimensions (\autoref{tab:formative-tokens}) and guide users in specifying each of them.
With the tool, users should be able to construct and revise an agent specification through interpretable components without first translating their entire routine into a monolithic prompt.

\textbf{DG2: Support in-context reconfiguration during browsing.}
The tool should allow users to update an agent's configuration as their monitoring criteria emerge and evolve while browsing (\textbf{C2}).
Such updates should be incorporated without requiring users to leave the browsing flow or defer changes for later.
With the tool, users should be able to turn realizations prompted by encountered content into configuration changes at the moment they arise, while retaining control over whether those changes are applied.

\textbf{DG3: Enable immediate verification of configuration effects.}
The tool should help users assess how a configuration, or a change to it, affects the agent's behavior before executing the agent (\textbf{C3}).
It should make the relationship between the current specification and the content it covers visible and update this feedback as the specification changes.
With the tool, users should be able to verify and refine a configuration without repeatedly executing the agent and inspecting its results.

\textbf{DG4: Support coordinated configuration across heterogeneous sources.}
The tool should reduce the effort of configuring agents for multiple sources that serve the same monitoring need (\textbf{C4}).
It should help users create source-specific configurations without repeatedly specifying the same intent from scratch.
When a monitoring criterion changes, the tool should also help propagate that change across the relevant source-specific configurations, while allowing users to review and confirm how it is applied to each source.

\section{\name{}}
\label{sec:system}

In this section, we first define the Parametric Agent Specification (PAS), the structured representation of an agent on which every mechanism of \name{} operates (\S\ref{sec:pas}), and then introduce an overview of \name{} (\S\ref{sec:overview}).
We then describe the system design in detail, following the progression from agent specification (\S\ref{sec:specify}), to reconfiguration in context (\S\ref{sec:reconfigure}), and verification of configuration effects (\S\ref{sec:verify}).
We further describe cross-agent coordination of configuration changes (\S\ref{sec:coordinate}) and agent execution (\S\ref{sec:execute}), followed by the implementation details (\S\ref{sec:implementation}).

\subsection{Parametric Agent Specification}
\label{sec:pas}
\name{} represents the configuration of each agent as a structured \emph{Parametric Agent Specification} (PAS).
A PAS consists of six \emph{agentic tokens} organized across three aspects (\autoref{tab:pas}):
the Provenance aspect specifies which web page the agent reads and in which order it reads the items (\textit{source} and \textit{order});
the Attention aspect specifies which items the agent attends to by recency, count, and topic (\textit{timerange}, \textit{limit}, and \textit{focus}); and the Collect aspect specifies which fields the agent extracts from each attended item (\textit{schema}).
This decomposition directly reflects the three stages and six recurring dimensions identified in our formative study (\S\ref{sec:findings}, \autoref{tab:formative-tokens}).
Following the principle of reification~\cite{beaudouinlafon2000reification}, which turns an abstract concept into an object users can act on, a PAS makes each decision of a monitoring routine an editable token.

\begin{table*}[t]
  \caption{The six agentic tokens of a PAS (parametric: a closed set of values; semantic: an open value with an optional annotation), illustrated with the GitHub Issues agent from our user study.}
  \label{tab:pas}
  \small
  \begin{tabular}{@{}llp{1.6cm}p{6.6cm}p{4.2cm}@{}}
    \toprule
    Aspect & Token & Kind & Values & Example \\
    \midrule
    Provenance & \texttt{source} & semantic & the URL the agent reads, with an optional annotation & GitHub.com/browser-use/browser-use/issues \\
    Provenance & \texttt{order} & parametric & recently updated, most popular, most discussed & recently updated \\
    Attention & \texttt{timerange} & parametric & 1 hour, 6 hours, 24 hours, 48 hours, 7 days, 30 days & past 24 hours \\
    Attention & \texttt{limit} & parametric & 1 to 100 items & 25 \\
    Attention & \texttt{focus} & semantic & topic terms to include or leave out, with an optional annotation in the user's words & browser crashes \\
    Collect & \texttt{schema} & semantic & the fields extracted from each attended item, with an optional annotation & title, labels, date \\
    \bottomrule
  \end{tabular}
\end{table*}

We categorize the tokens into two kinds according to their value space.
A parametric token (\textit{order}, \textit{timerange}, and \textit{limit}) takes its value from a closed set, and changing it means selecting another value.
A semantic token (\textit{source}, \textit{focus}, and \textit{schema}) takes a concise, open-ended value and, when needed, an optional annotation to clarify what the value means.
Users typically add an annotation when the value alone is ambiguous, when they need compound conditions, or when they want to leave something out.
For instance, a focus with the value ``bug, crash, playwright'' and the annotation ``specifically Playwright migration bugs, no general bugs'' makes the agent attend to migration bugs only.
\name{} composes the six token values into a single natural-language instruction using a fixed template. The resulting instruction is then used by the agent to guide its execution:
\begin{center}
\fbox{\parbox{0.95\linewidth}{
\centering
Tracking \textit{focus} on \textit{source}, ordered by \textit{order}, within a limit of \textit{limit} items, extracting \textit{schema}, over the \textit{timerange}.
}}
\end{center}

Informed by the recurring routines from the formative study (\S\ref{sec:findings}), the six-token PAS design targets item-level monitoring on individual web pages, using semantic-token annotations to express compound filtering conditions.
More specialized needs, such as cross-item comparisons or multi-step interactions across pages, fall outside the current token set and remain for future extension.

\subsection{System Overview}
\label{sec:overview}

\name{} is an agentic browser that helps users configure web agents for a standing information need directly on the web pages they monitor.
It uses PAS as each agent's underlying representation, and its design follows the four design goals from our formative study.
As shown in \autoref{fig:teaser}, the interface of \name{} consists of three panels: (A) \textit{Agent Configuration Panel}, where users configure agents for the monitoring objective; (B) \textit{Web Page Panel}, where users configure agents through items on the monitored page and inspect how those items are covered or excluded under the current agent configuration; and (C) \textit{Collected Items Panel}, which aggregates the items collected by all agents.

Users begin by describing a standing monitoring objective in natural language (\autoref{fig:teaser} a).
\name{} creates one agent for each source named in the objective and lists them in Agent Configuration Panel (A).
Each agent is specified by a PAS (\S\ref{sec:pas}), whose six agentic tokens users can inspect and edit to configure that agent (\autoref{fig:teaser} b, \textbf{DG1}).
Users can also type an NL command for the objective, which \name{}'s Cross-Agent Coordination Mechanism translates into a source-specific proposed change for each agent (\autoref{fig:teaser} c, \textbf{DG4}).

By selecting an agent, users can inspect its monitored page in Web Page Panel (B) and configure the agent in the context of that page (\textbf{DG2}).
When users right-click a web element, \name{} opens a Smart Actions menu with proposed PAS changes derived from the selected element (d).
Selecting a Smart Action places the proposed change beside the affected token in Agent Configuration Panel, where users can inspect, accept, or reject it (e).

To help users evaluate current and proposed configurations, \name{} provides Coverage Lens in Web Page Panel (\textbf{DG3}).
Coverage Lens uses a \emph{semantic bridge}, a mapping between the Attention tokens of the PAS and the items on the web page (\S\ref{sec:reconfigure}), to show which items are covered or excluded by the current PAS and which token causes each exclusion (f).
When users hover over a proposed change, Coverage Lens previews the resulting item coverage, allowing them to inspect its effects before accepting the change or executing the agent.
Once users accept a change from Smart Actions for one agent, the Cross-Agent Coordination Mechanism propagates it to the objective's other agents as proposed changes, which users can accept or reject per agent (\textbf{DG4}).

Each agent executes either periodically at its configured interval (\autoref{fig:teaser} h)
or immediately through \emph{Execute now} (\autoref{fig:teaser} g), using its current PAS to determine what to collect.
The resulting items are aggregated in Collected Items Panel (C).

\subsection{Specifying Monitoring Routines with Agentic Tokens}
\label{sec:specify}

With a prompt-based interface, users have to translate their habitual monitoring routines~\cite{kellar2007monitoring} into one monolithic instruction (\textbf{C1}).
To scaffold this specification process (\textbf{DG1}), \name{} initializes a PAS for each agent from the user's objective and then lets users revise it one token at a time.

\paragraph{Initializing Agent Specifications.}
When a user describes an objective in natural language, for example ``follow crash reports about our browser-automation library on its GitHub issue tracker and on Hacker News'', \name{} creates one agent for each source mentioned in the objective (\autoref{fig:teaser} A).
For each agent, \name{} sets the \textit{source} token to the URL of the source and instructs the LLM to generate, from the objective and the source, an agent name and an initial value for each of the other five tokens.
Users thus begin with a complete initial PAS for each source-specific agent, which they can subsequently inspect and revise.

\paragraph{Agent Configuration.}
Users configure an agent by editing its PAS through three channels.
Direct token editing and NL commands support changes that users already have in mind and can explicitly articulate.
In contrast, Smart Actions (\S\ref{sec:reconfigure}) support changes that arise while users inspect monitored content.

\begin{figure}[t]
  \begin{minipage}[t]{0.48\columnwidth}
    \centering
    \includegraphics[width=\linewidth]{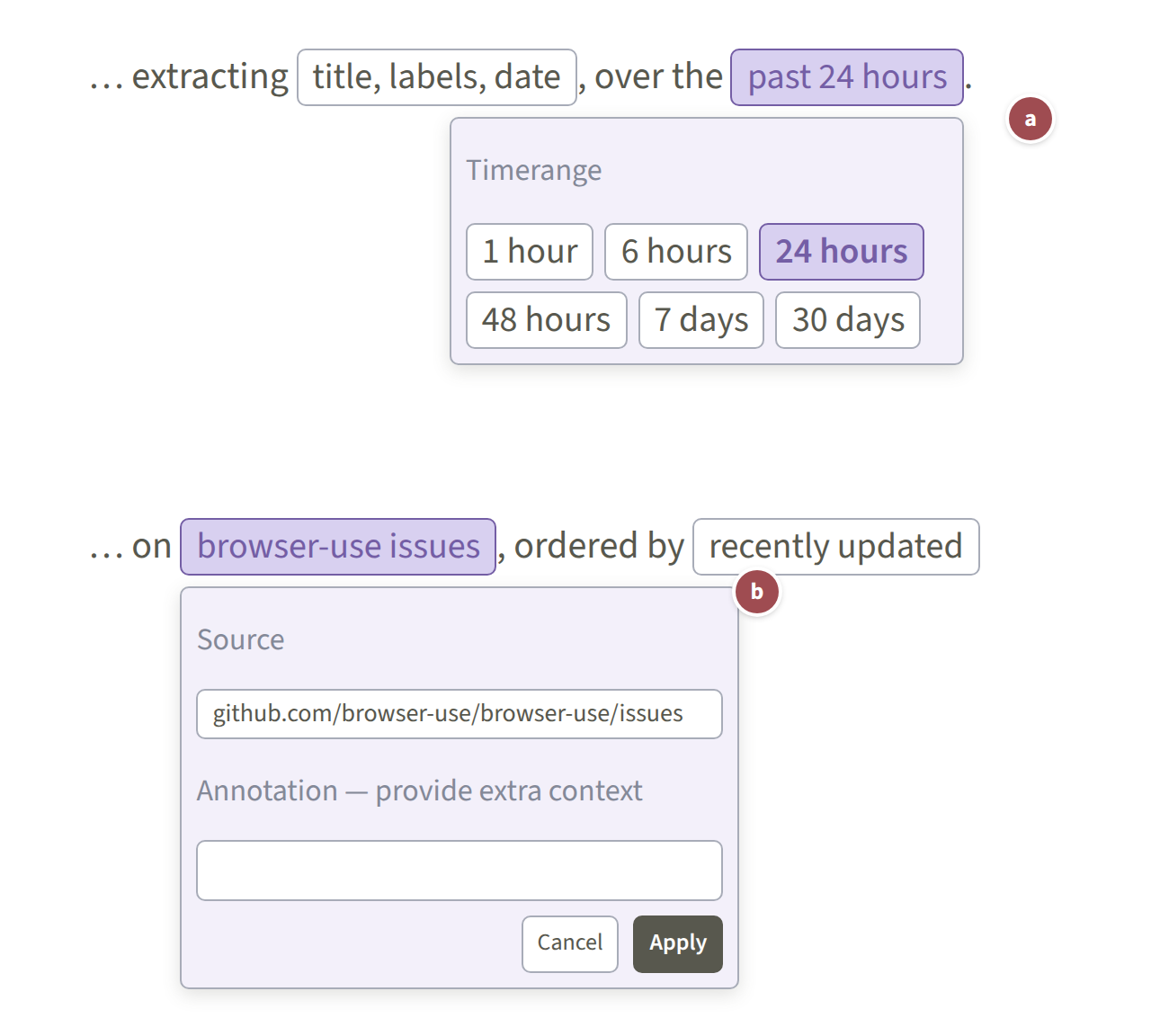}
  \end{minipage}\hfill
  \begin{minipage}[t]{0.48\columnwidth}
    \centering
    \includegraphics[width=\linewidth]{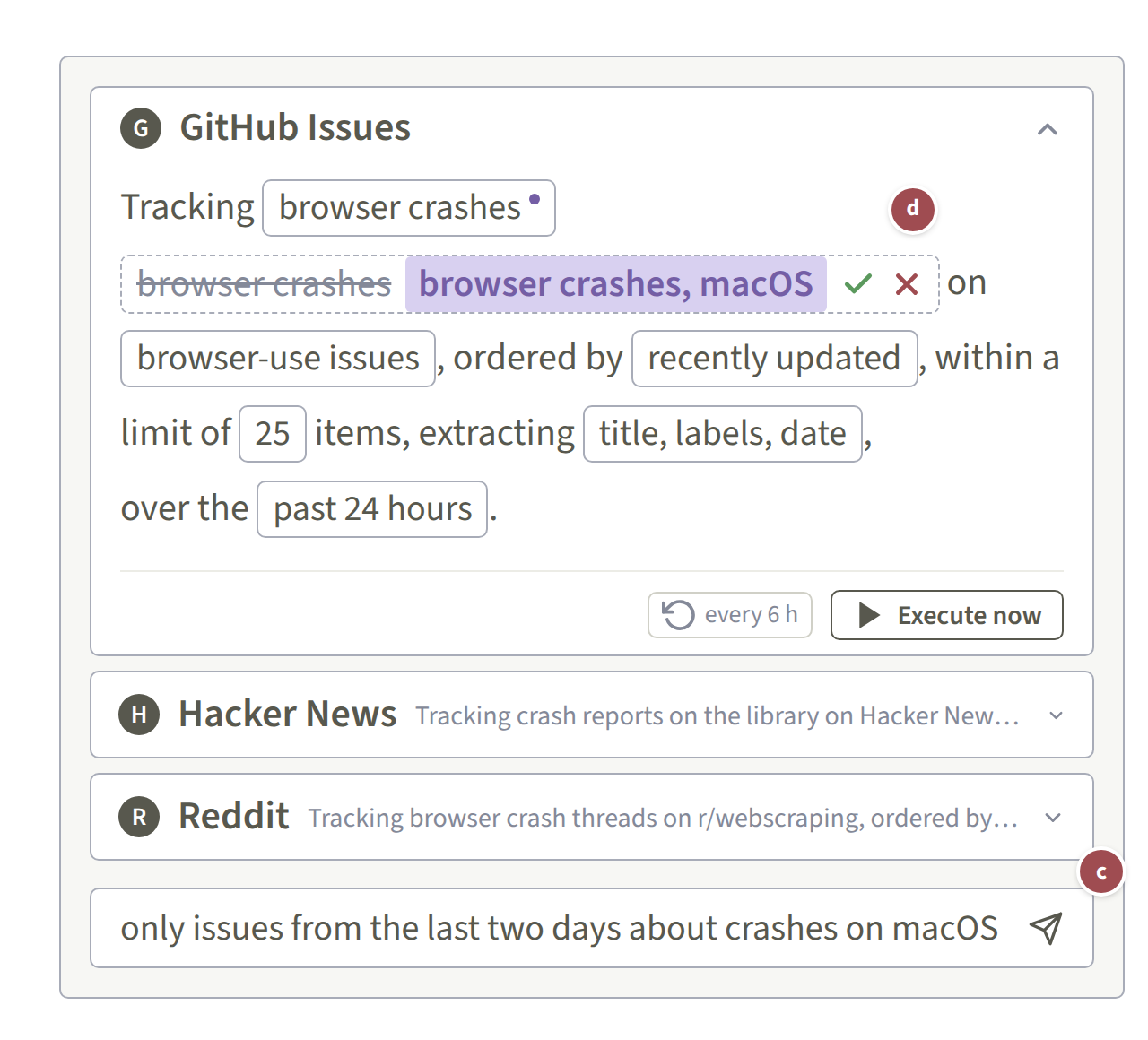}
  \end{minipage}
  \caption{Configuring an agent in Agent Configuration Panel. Left, direct token editing: clicking a parametric token opens a drop-down menu of its available values (a), while clicking a semantic token opens a text editor for its value and an optional annotation field (b). Right, natural-language commands: users type a command in the box at the bottom of the panel (c); each proposed change appears beside its token, with a check mark to accept it and a cross to reject it (d).}
  \Description{Two screenshots of Agent Configuration Panel showing the token-editing and natural-language command channels. The left screenshot stacks two token editors, each opened from a highlighted token in the specification sentence. In the upper one (a), the timerange token "past 24 hours" is highlighted and a drop-down labeled Timerange sits below it, offering six buttons in two rows, 1 hour, 6 hours, 24 hours, 48 hours, 7 days, and 30 days, with 24 hours selected. In the lower one (b), the source token "browser-use issues" is highlighted and an editor labeled Source opens below it with a text field holding the URL github.com/browser-use/browser-use/issues, a second field labeled "Annotation, provide extra context" left empty, and Cancel and Apply buttons. The right screenshot shows the whole panel: the expanded GitHub Issues card, collapsed Hacker News and Reddit cards below it, and at the bottom a command box holding the typed command "only issues from the last two days about crashes on macOS" (c). Inside the card, a dashed outline beneath the focus token holds the current value "browser crashes" struck through beside the proposed value "browser crashes, macOS", with a green check mark to accept and a red cross to reject (d), while the remaining tokens of the sentence are unchanged.}
  \label{fig:config}
\end{figure}

\textbf{Token editing.}
Clicking a token in Agent Configuration Panel opens a drop-down menu of available values for a parametric token (\autoref{fig:config} a), or a text field and an optional annotation field for a semantic token (\autoref{fig:config} b).
The \textit{source} token is displayed as the name of the source, and its editor shows the URL that the agent reads.
Once the user applies a value, \name{} saves the updated PAS of that agent, and the agent reads the saved PAS at its next execution (\S\ref{sec:execute}).

\textbf{NL commands.}
Alternatively, users can type an NL command in the command box at the bottom of Agent Configuration Panel (\autoref{fig:config} c), for example ``only issues from the last two days about crashes on macOS''.
\name{} instructs the LLM to translate the command into token changes.
Each resulting proposed change appears next to the current value of the token it affects, with a check mark to accept it and a cross to reject it (\autoref{fig:config} d).
\name{} saves a change to the PAS only once the user accepts it.
Users thus retain the final decision on every change that the LLM proposes, 
and a proposed change that the user neither accepts nor rejects is discarded when the agent next executes.
A command that mentions an agent with ``@'' targets that agent, whereas an untargeted command is proposed to every agent of the objective (\S\ref{sec:coordinate}).

\begin{figure}[t]
  \centering
  \includegraphics[width=\columnwidth]{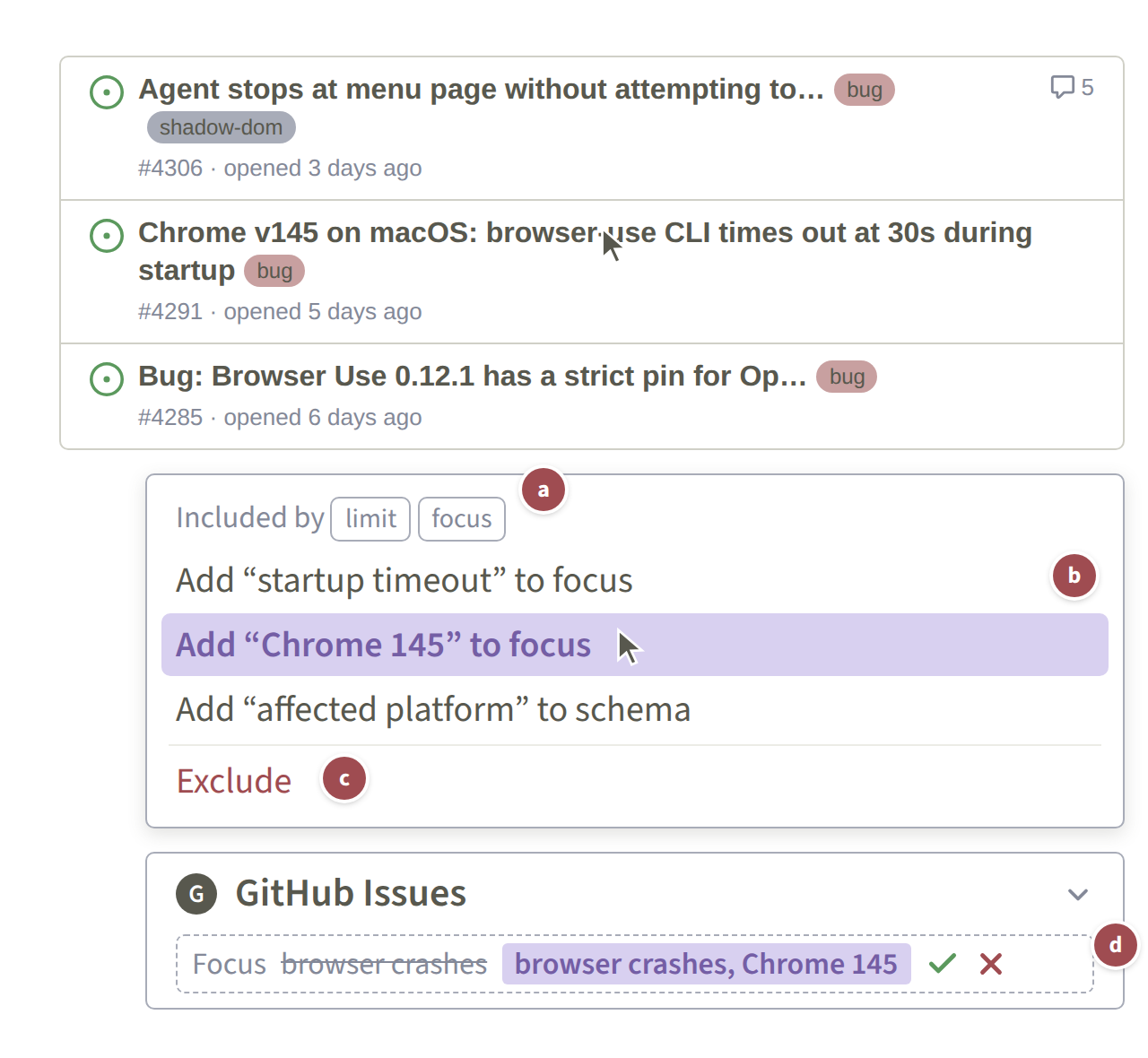}
  \caption{Smart Actions on the issue ``Chrome v145 on macOS: browser-use CLI times out at 30s during startup''. At the top, the menu shows the Attention tokens that include the issue (a), followed by three proposed changes (b) and an Exclude entry (c). The selected change is then placed beside the agent's \textit{focus} token in Agent Configuration Panel, where the user can accept or reject it (d).}
  \Description{Screenshot sequence in three stacked parts showing a right-click on a page item turning into a proposed token change. At the top, three issue rows from the GitHub issues page: "Agent stops at menu page without attempting to..." (number 4306, opened 3 days ago), "Chrome v145 on macOS: browser-use CLI times out at 30s during startup" (number 4291, opened 5 days ago), and "Bug: Browser Use 0.12.1 has a strict pin for Op..." (number 4285, opened 6 days ago), with the cursor resting on the middle one. In the center, the Smart Actions menu opened for that issue begins with the line "Included by" followed by the token chips limit and focus (a), then lists three proposed changes (b): "Add startup timeout to focus", "Add Chrome 145 to focus" (highlighted under the cursor), and "Add affected platform to schema". A dividing line separates them from the last entry, "Exclude" (c). At the bottom, the GitHub Issues card in Agent Configuration Panel shows the resulting proposal in a dashed outline at the Focus row: the current value "browser crashes" struck through, the proposed value "browser crashes, Chrome 145" beside it, and a check mark and a cross for accepting or rejecting it (d).}
  \label{fig:smartactions}
\end{figure}

\subsection{Reconfiguring in Context with Smart Actions}
\label{sec:reconfigure}
While browsing a source, users often recognize items that should change what the agent collects.
With a prompt, however, they must leave the page to edit the prompt or postpone the change, and a postponed change is often forgotten (\textbf{C2}).
To support reconfiguration in context (\textbf{DG2}), we design Smart Actions, which convert a right-click on a web element into proposed changes to the PAS, thereby allowing users to reconfigure the agent on the page where they recognize the need.

Smart Actions and Coverage Lens (\S\ref{sec:verify}) are supported by a \emph{semantic bridge}, a mapping that records, for each of the three Attention tokens of the current PAS, which items on the page its current value includes or excludes.
To build the bridge, \name{} provides the LLM with the PAS and the items on the page in one request and instructs it to identify, for each Attention token, the items that its current value includes.
These are the items whose date falls inside the \textit{timerange}, the first \textit{limit} items in the agent's order, and the items that match the \textit{focus}.
\name{} builds the bridge when a page is loaded and rebuilds it whenever any token value changes.

When the user right-clicks a web element in Web Page Panel, \name{} opens a menu at the cursor, as shown in \autoref{fig:smartactions}.
At the top, the menu shows the Attention tokens whose current values include the selected element (a), as recorded in the semantic bridge.
Below them, it presents up to three proposed changes (b) and an \textit{Exclude} entry (c).
To generate the proposed changes, \name{} provides the LLM with the selected element, the current agent's PAS, the PASes of agents monitoring the user's other sources, and the user's recent changes.
Including the other agents' PASes and recent changes keeps proposed changes aligned across sources and prevents the LLM from re-proposing changes the user has already made.
Each proposed change is phrased as a short instruction that identifies the token it modifies.
For instance, right-clicking the issue ``Chrome v145 on macOS: browser-use CLI times out at 30s during startup'' on the tracker yields three proposed changes: adding ``startup timeout'' to the \textit{focus}, adding ``Chrome 145'' to the \textit{focus}, and adding ``affected platform'' to the \textit{schema} (b).
The \textit{Exclude} entry proposes adding the topic of the right-clicked element to the \textit{focus} as a term to leave out (c), so that users can exclude as well as include items from the page.
Selecting a proposed change places it beside the token it affects in Agent Configuration Panel (d), where the user can hover over it to preview its effect on item coverage (\S\ref{sec:verify}), and accept or reject it in the same manner as a change proposed from an NL command (\S\ref{sec:specify}).

\subsection{Verifying Configuration Effects with Coverage Lens}
\label{sec:verify}

\begin{figure}[t]
  \centering
  \includegraphics[width=\columnwidth]{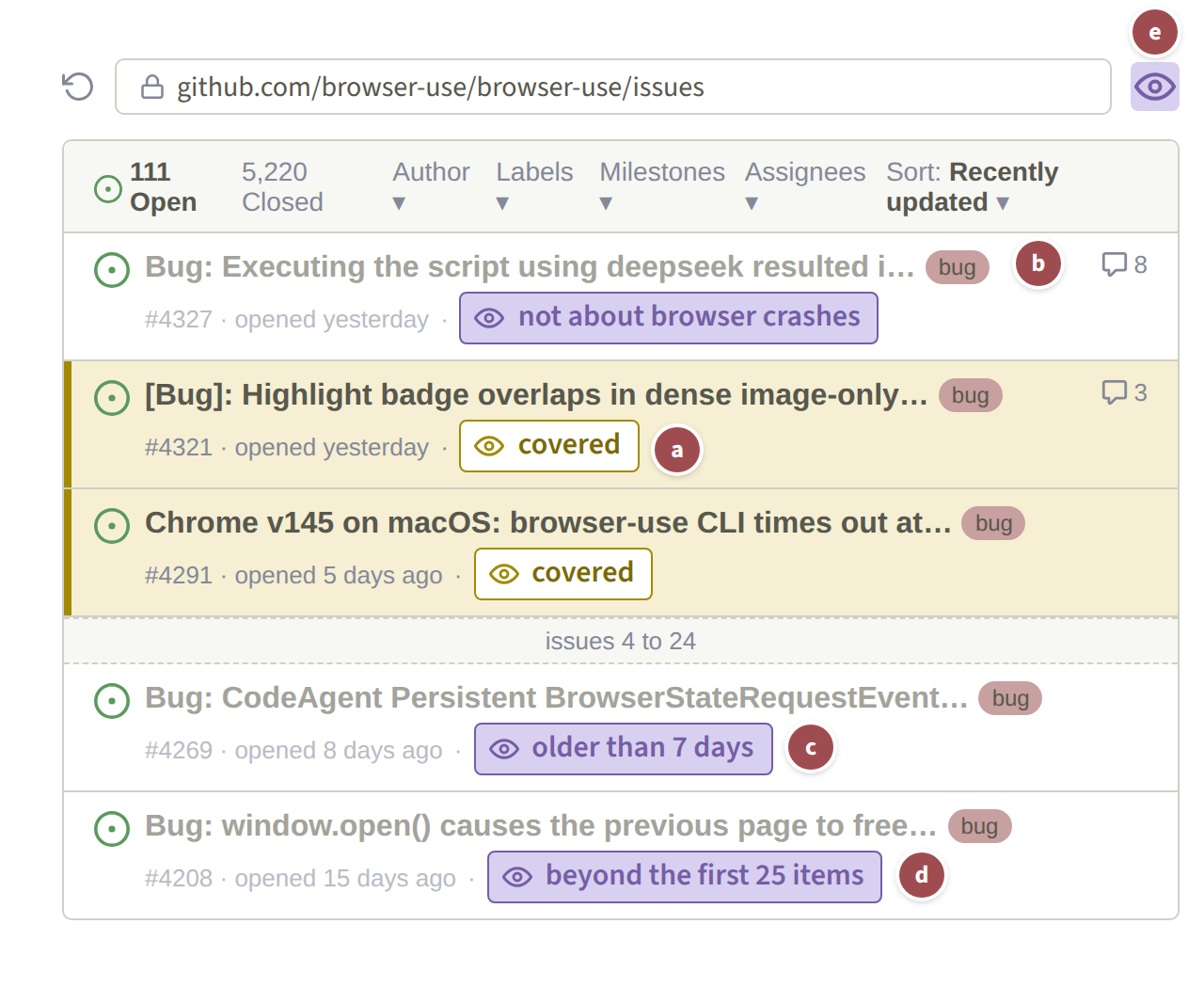}
  \caption{Coverage Lens for the GitHub Issues agent after the user changes the \textit{timerange} from 24 hours to 7 days. The items covered by the PAS are tinted and tagged (a), while excluded items are tagged with the token responsible for their exclusion: the \textit{focus} (b), the \textit{timerange} (c), or the \textit{limit} (d). The eye icon in the upper-right corner of Web Page Panel switches Coverage Lens on and off (e).}
  \Description{Screenshot of Web Page Panel with Coverage Lens on, tagging each issue with its coverage verdict. The URL bar at the top holds github.com/browser-use/browser-use/issues, and an eye icon at the upper right is shown active (e). Below it the issue list header reads "111 Open, 5,220 Closed" with the Author, Labels, Milestones, and Assignees filters and "Sort: Recently updated". Five issue rows are visible, each carrying one eye-icon tag under its title. The row "Bug: Executing the script using deepseek resulted i..." (number 4327, opened yesterday) is greyed and tagged "not about browser crashes" (b). The next two rows, "[Bug]: Highlight badge overlaps in dense image-only..." (number 4321, opened yesterday) and "Chrome v145 on macOS: browser-use CLI times out at..." (number 4291, opened 5 days ago), are tinted, marked with a thick bar along their left edge, printed in full-strength text, and tagged "covered" (a). A dashed divider labeled "issues 4 to 24" stands for the collapsed middle of the list. Below it, "Bug: CodeAgent Persistent BrowserStateRequestEvent..." (number 4269, opened 8 days ago) is greyed and tagged "older than 7 days" (c), and "Bug: window.open() causes the previous page to free..." (number 4208, opened 15 days ago) is greyed and tagged "beyond the first 25 items" (d). Covered and excluded rows are thus distinguished by tint, by the left edge bar, and by the wording of the tag.}
  \label{fig:lens}
\end{figure}

With a prompt, users can only learn whether a change does what they intend by executing the agent and inspecting what it collected, so that each check requires an execution (\textbf{C3}).
To enable immediate verification (\textbf{DG3}), we design Coverage Lens, which marks on the web page which items the current PAS covers, as shown in \autoref{fig:lens}.
Hovering over a proposed change updates this preview as feedforward~\cite{vermeulen2013feedforward}, letting users check whether the LLM's interpretation matches their intent before execution.

Users activate Coverage Lens for the currently selected agent by clicking the eye icon in the upper-right corner of Web Page Panel (\autoref{fig:lens} e).
Coverage Lens remains active until the user switches it off.
Coverage Lens reads the semantic bridge, in which the current value of each Attention token includes or excludes every item on the page (\S\ref{sec:reconfigure}).
An item included by all three tokens is tinted and tagged as \textit{covered} (a).
Otherwise, it is tagged with every token that excludes it, for example ``not about browser crashes'' (b), ``older than 7 days'' (c), or ``beyond the first 25 items'' (d).
Since the \textit{order} token determines page sorting, Web Page Panel displays items in the agent's order, and the \textit{limit} token applies to the first \textit{limit} items.
For example, \autoref{fig:lens} shows the GitHub Issues page after setting \textit{timerange} to 7 days: crash-related issues within those 7 days become covered (a), while excluded items are tagged with the token responsible for their exclusion (b--d).

Coverage Lens also supports previewing proposed changes before users accept them.
A proposed change may come from a value in a token editor, an NL command, or a Smart Action.
When Coverage Lens is on, hovering over a proposed change temporarily recomputes the semantic bridge under the PAS with that change and updates Coverage Lens to show which items it covers.
As users move across proposed changes, the bridge and Coverage Lens update accordingly, allowing them to compare the effects of alternative values before choosing one.
When the pointer leaves the proposed changes without a choice, Coverage Lens returns to the coverage of the current PAS.
Once the user accepts or applies a proposed change, \name{} saves it to the PAS and keeps the bridge computed for it.
Since Coverage Lens relies on the semantic bridge to predict item coverage before execution, we evaluate both its accuracy against ground truth and its agreement with agent execution in \S\ref{sec:techeval}.

\subsection{Coordinating Configuration across Sources}
\label{sec:coordinate}

\begin{figure}[t]
  \centering
  \includegraphics[width=\columnwidth]{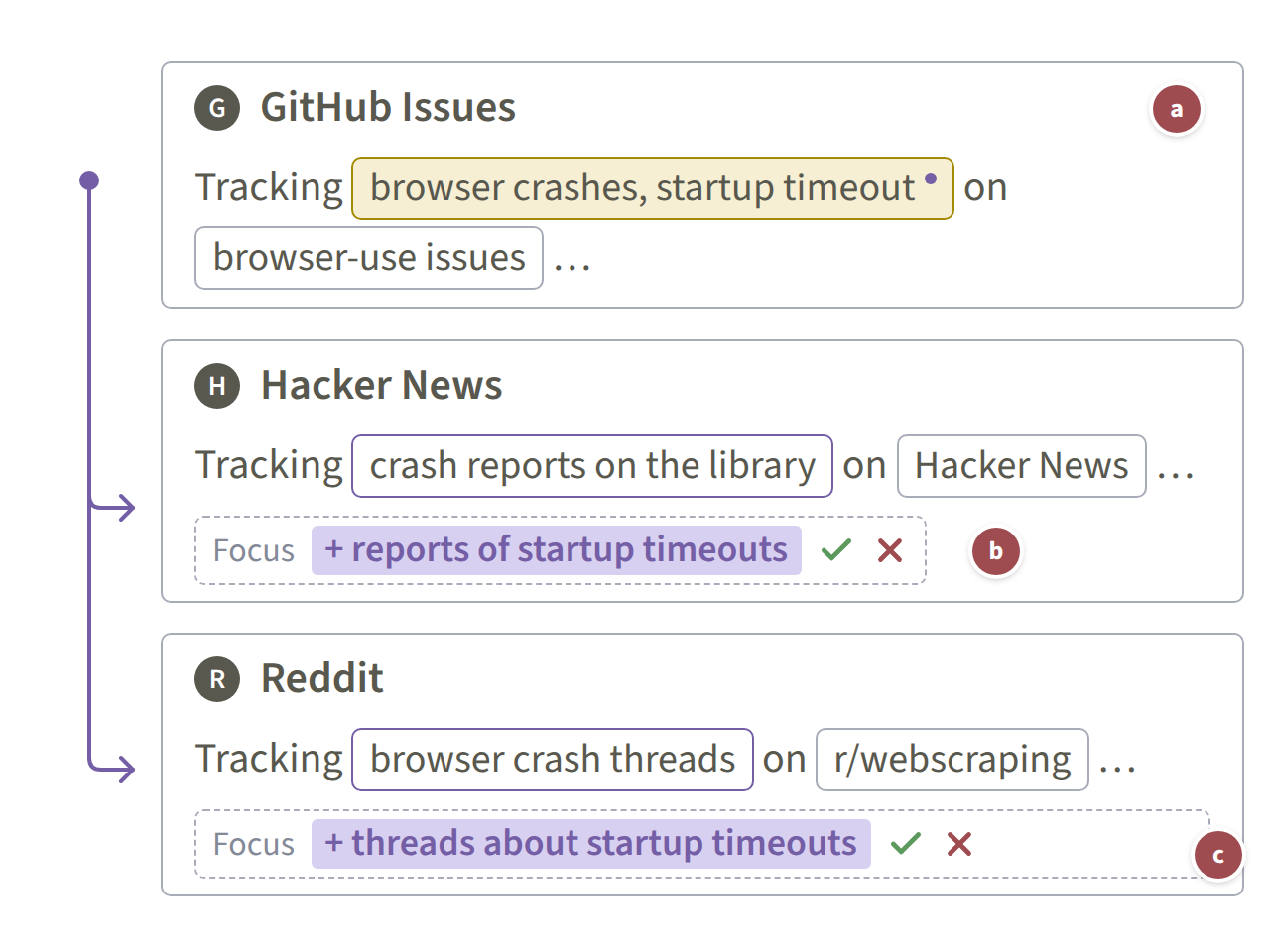}
  \caption{Propagation of a change accepted from Smart Actions to other agents. The term ``startup timeout'', accepted for the \textit{focus} token of the GitHub Issues agent (a), is propagated as proposed changes to the \textit{focus} token of every other agent under the same objective, rephrased for its source (b, c). }
  \Description{Screenshot of three agent cards connected by arrows, showing one accepted change propagating to the other agents of the objective. The GitHub Issues card sits at the top (a); its focus token is outlined and tinted and now reads "browser crashes, startup timeout", followed by the rest of the sentence, "on [browser-use issues]...". A line runs from that token down the left side and branches into two arrows, one pointing into the Hacker News card and one into the Reddit card below it. The Hacker News card reads "Tracking [crash reports on the library] on [Hacker News]..." and carries a proposed change in a dashed outline at its Focus row, "+ reports of startup timeouts", with a check mark and a cross (b). The Reddit card reads "Tracking [browser crash threads] on [r/webscraping]..." and carries the proposed change "+ threads about startup timeouts", also with a check mark and a cross (c). The two propagated proposals modify the same focus token as the accepted change but are worded for their own source and are still awaiting a decision.}
  \label{fig:propagation}
\end{figure}

A standing information need often spans several sources, requiring users to configure each source's agent separately and revise each manually whenever a criterion changes (\textbf{C4}).
To support coordinated configuration (\textbf{DG4}), \name{} provides Cross-Agent Coordination Mechanism, which propagates a change made for the objective to the matching token of every agent.
Because all PASes share the same six-token structure, a change can be propagated across agents through the same token while being adapted to the terminology and content of each source.

Whether a change is propagated to the other agents depends on how it is initiated.
For an untargeted NL command, \name{} treats the command as applying to the objective as a whole.
\name{} generates one proposed change for each agent, phrased for that agent's source, and places the change at the token it affects, where it remains pending until the user accepts or rejects it.
For a Smart Action, the selected change is first proposed for the agent whose page the user is browsing.
Once the user accepts that change, \name{} generates proposed changes for the other agents of the objective.
In contrast, direct token edits and NL commands targeted to one agent with ``@'' remain local to that agent, since the user has addressed that agent explicitly.

To propagate a change to another agent, \name{} provides the LLM with the change, the PAS of that agent, and the source that agent reads, and instructs it to phrase the change as a value for the same token in the terms of that source.
\name{} places the resulting proposed change at that token for the user to accept or reject, as shown in \autoref{fig:propagation}.
For instance, after the user adds ``startup timeout'' to the GitHub Issues agent's \textit{focus} through Smart Actions (a), \name{} proposes ``reports of startup timeouts'' for the Hacker News agent (b) and ``threads of startup timeouts'' for the Reddit agent (c).

Propagated changes take effect only once accepted for the target agent and are otherwise discarded, allowing users to filter out changes that do not suit a source.
If a change has no meaningful counterpart on a target source, \name{} does not propose it for that agent.
If a change conflicts with an existing token value, for example by proposing a term that the target agent currently excludes, \name{} passes that agent's current PAS to the LLM, which proposes a reconciled value for that token.
\name{} then displays the proposed value beside the current one for the user to accept, reject, or override by editing the token directly.

\subsection{Executing Agents}
\label{sec:execute}

Each agent executes periodically at the interval set for it in Agent Configuration Panel (\autoref{fig:teaser} h).
\autoref{alg:execution} summarizes the execution loop.
On each scheduler cycle, \name{} selects the agents whose execution intervals have elapsed, executes them in parallel, merges the items they collect into Collected Items Panel, and removes duplicates.
When an agent executes, \name{} loads the web page and, as when building the semantic bridge, provides the LLM with the PAS and the items on the page and instructs it to identify the items the PAS covers.
\name{} then opens the covered items and extracts the fields specified by the \textit{schema} token.
Users can also execute an individual agent immediately by clicking its \textit{Execute now} button (\autoref{fig:teaser} g), which bypasses the scheduler and runs the same steps.

\subsection{Implementation Details}
\label{sec:implementation}

\name{} is implemented as an Electron application in TypeScript with React.
Each agent's web page is loaded in its own webview, over which Coverage Lens and the Smart Actions menu are rendered.
Every call to the LLM uses gpt-5.4-nano through the OpenAI Responses API with structured JSON output.
Agents execute through a Playwright pipeline that loads the web page, identifies the items the PAS covers, and extracts their specified fields.
The prompts and output schemas of all LLM calls are provided in the Supplementary Material.

Building the semantic bridge invokes one LLM call per page load or token edit, whose input size scales with the number of items on the page.
On the static snapshots from our user study in \S\ref{sec:study}, this call averaged $1.4 \pm 0.7$ seconds on 25-item pages and $2.1 \pm 0.9$ seconds on 30-item pages, whereas executing an agent averaged $3.8 \pm 1.1$ seconds.
Since the scheduler executes due agents in parallel (\autoref{alg:execution}), adding sources increases the number of LLM calls, while total execution time remains governed by the slowest source within API concurrency limits.
The user study described in \S\ref{sec:study} was conducted on a MacBook Pro (M2 Max processor, 36\ GB of memory) with a mouse.

\begin{algorithm}[t]
\caption{Execution loop of an objective's agents}
\label{alg:execution}
\SetKwInOut{Input}{Input}
\SetKwInOut{Output}{Output}
\Input{$\mathcal{A}$, the agents of one objective, each with a PAS and an interval}
\Output{$\mathcal{C}$, the collected items}
\BlankLine
\While{the objective is open}{
  wait for the next scheduler cycle\;
  $due \leftarrow \{a \in \mathcal{A} : \text{interval}(a) \text{ has elapsed}\}$\;
  \ForEach{$a \in due$ \emph{in parallel}}{
    $I_a \leftarrow \textsc{Execute}(a, \text{PAS}(a))$ \tcp*{Playwright pipeline; the LLM decides which items the PAS covers}
  }
  $\mathcal{C} \leftarrow \textsc{Merge}(\mathcal{C}, \bigcup_{a \in due} I_a)$ \tcp*{removes duplicates}
}
\end{algorithm}

\section{Usage Scenario}
\label{sec:scenario}

\begin{figure*}[t]
  \centering
  \includegraphics[width=\textwidth]{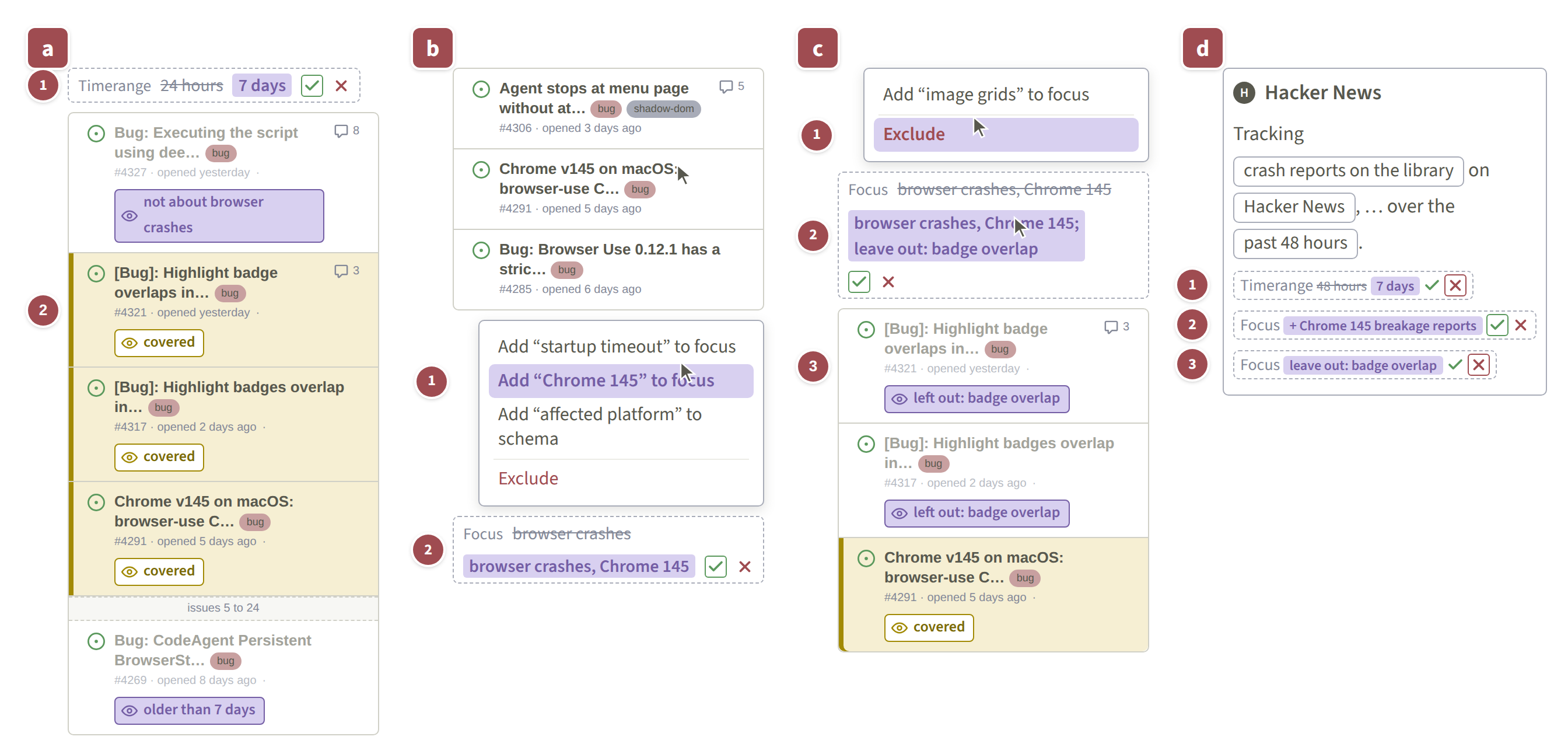}
  \caption{The usage scenario. (a) Maya accepts ``7 days'' on the \textit{timerange} (1), and three issues become covered (2). (b) She right-clicks the Chrome 145 issue and selects ``Add Chrome 145 to focus'' (1); the change appears at the \textit{focus} token, where she accepts it (2). (c) She chooses \textit{Exclude} on a badge issue (1); the proposed \textit{focus} value appears at the token (2), and, as she hovers over it, Coverage Lens tags both badge issues as left out while the Chrome issue stays covered (3). (d) On the Hacker News agent she rejects ``7 days'' (1), accepts ``Chrome 145 breakage reports'' (2), and rejects the badge exclusion (3).}
  \Description{Four screenshot panels, labeled a to d, following one usage scenario in order; numbered markers within each panel give the order of steps inside it. Panel a shows a proposed timerange change at the top, "24 hours" struck through beside "7 days", with the check mark boxed to mark acceptance (1), and below it the issue list in which three rows (numbers 4321, 4317, and 4291) are tinted, bar-marked, and tagged "covered" (2), while number 4327 is tagged "not about browser crashes", a divider reads "issues 5 to 24", and number 4269 is tagged "older than 7 days". Panel b shows three issue rows with the cursor on "Chrome v145 on macOS", the Smart Actions menu listing "Add startup timeout to focus", "Add Chrome 145 to focus" (highlighted under the cursor, 1), "Add affected platform to schema", and "Exclude"; beneath it the Focus row shows "browser crashes" struck through beside "browser crashes, Chrome 145" with the check mark boxed (2). Panel c shows a menu fragment with "Add image grids to focus" above a highlighted "Exclude" entry under the cursor (1), then the Focus row where "browser crashes, Chrome 145" is struck through beside the proposed value "browser crashes, Chrome 145; leave out: badge overlap" with the check mark boxed (2), and below it the issue list in which the two badge-overlap issues (numbers 4321 and 4317) are now greyed and tagged "left out: badge overlap" while the Chrome issue (number 4291) stays tinted and tagged "covered" (3). Panel d shows the Hacker News card, "Tracking [crash reports on the library] on [Hacker News], ... over the [past 48 hours].", with three propagated proposals below it: a timerange change from "48 hours" to "7 days" with the cross boxed to mark rejection (1), a focus addition "+ Chrome 145 breakage reports" with the check mark boxed (2), and a focus addition "leave out: badge overlap" with the cross boxed (3).}
  \label{fig:scenario}
\end{figure*}

In this section, we present a usage scenario to illustrate how the mechanisms of \name{} work together.
Suppose Maya is the maintainer of browser-use, a browser-automation library.
She wants to track the crashes that her users encounter, which are reported on the library's GitHub issue tracker and discussed on Hacker News, but she cannot read every issue and every story each day.

\textbf{Specifying.}
Maya opens \name{} and types one objective, ``follow crash reports about browser-use on its GitHub issue tracker and on Hacker News'' (\autoref{fig:teaser}~a).
\name{} parses the two sources named in the objective and creates the GitHub Issues agent and the Hacker News agent, each configured by its own PAS (b).
From the PAS of each agent, Maya can see how her objective is translated into source-specific monitoring behavior.
For example, the GitHub Issues agent attends to ``browser crashes'' on the browser-use issue tracker, orders issues by ``recently updated'', considers up to ``25'' items, extracts ``title, labels, and date'', and looks back over the ``past 24 hours''.
Maya selects the GitHub Issues agent and activates Coverage Lens, seeing that no crash issues are covered under the 24-hour \textit{timerange}.
Since reports on this tracker arrive over a week, she finds the 24-hour \textit{timerange} too short and types ``look back a week'' in the NL command box (c).
The proposed change to ``7 days'' then appears at the \textit{timerange} token of both agents.
She accepts it on the GitHub Issues agent, and three issues become covered (\autoref{fig:scenario}~(a)).

\textbf{Reconfiguring in context.}
Maya then scans the issues that the GitHub Issues agent covers in Web Page Panel.
Among them, she reaches the issue ``Chrome v145 on macOS: browser-use CLI times out at 30s during startup'', one of the three covered issues.
She realizes that if Chrome 145 causes startup failures, she wants every report of them.
She therefore right-clicks the issue.
The Smart Actions menu shows the tokens whose values include the issue, together with three proposed changes: adding ``startup timeout'' to the \textit{focus}, adding ``Chrome 145'' to the \textit{focus}, and adding ``affected platform'' to the \textit{schema}.
She selects the second one, and the proposed change appears at the \textit{focus} token, where she accepts it with the check mark (\autoref{fig:scenario}~(b)).

\textbf{Verifying and refining.}
Continuing through the covered issues with Coverage Lens still on, Maya notices two false matches under the current \textit{focus}, ``browser crashes, Chrome 145''.
Both report a rendering flaw involving overlapping highlight badges in dense image grids.
Under the current PAS, an execution collects both.
She therefore right-clicks one of them and chooses \textit{Exclude} (\autoref{fig:scenario}~(c)(1)).
\name{} names the topic of the issue, ``badge overlap'', and proposes adding it to the \textit{focus} as a term to leave out; the proposed value, ``browser crashes, Chrome 145; leave out: badge overlap'', appears beside the current one (c)(2).
When Maya hovers over it, Coverage Lens previews the change: both badge-overlap issues are tagged as left out, and the Chrome issue stays covered (c)(3).
Satisfied with this effect, she accepts the proposed value, and the Chrome issue is the only covered issue on the tracker.

\textbf{Coordinating.}
Next, Maya selects the Hacker News agent, and Web Page Panel shows the front page.
The PAS of this agent looks back 48 hours and attends to stories about crash reports on the library.
Three proposed changes are pending at its tokens.
One is the ``7 days'' timerange from her command; the other two are the \textit{focus} terms that \name{} has propagated from the changes she accepted on the tracker, rephrased for a discussion board.
She rejects ``7 days'', since the front page changes completely within a day or two.
Instead, she clicks the \textit{timerange} token and sets it to 24 hours, which \name{} saves to the PAS of this agent alone.
She accepts ``Chrome 145 breakage reports'' on the \textit{focus}, and rejects the badge exclusion, which concerns the tracker alone (\autoref{fig:scenario}~(d)).
After she switches Coverage Lens on, she sees that no story on the front page names the new build today.

\textbf{Executing.}
Maya clicks \textit{Execute now} on the GitHub Issues agent (\autoref{fig:teaser}~g), and the Chrome 145 issue appears in Collected Items Panel (C).
She executes the Hacker News agent in the same way, and it collects no story today, as Coverage Lens indicated.
She then sets both agents to execute every 24 hours (h).

In a single session, Maya has widened the \textit{timerange} of one agent and narrowed that of the other, excluded a class of false matches, and added the new Chrome build to both agents.
Coverage Lens has shown her the effect of each change before any execution, and from now on the two agents execute nightly and collect the new crash reports on both sources.
\section{User Study}
\label{sec:study}
To evaluate the effectiveness of \name{} in configuring standing web agents, we conducted a within-subjects user study with 12 participants.
In this study, we compared \name{} with a baseline system, which was developed to simulate how users configure web agents by writing prompts.
Both the formative study and the user study were approved by our institution's research ethics board.

\subsection{Study Setup}
\textbf{Participants.}
We recruited 12 participants (P1--P12; 5 men and 7 women; aged 21--35).
They were graduate students and early-career researchers from diverse backgrounds, including computer science, psychology, design, and education, and all of them monitored several web sources for their research and study.
All participants had prior experience with LLM-based agents, and most reported using these tools on a daily basis.
Each participant received \$30 for their participation.

\textbf{Tasks.}
We designed a within-subjects study in which each participant completed two tasks, one with \name{} and the other with the baseline.
In each task, participants monitored a standing objective across three web sources, with one agent per source.
In Task A, participants monitored user feedback on an open-source project by checking its GitHub Issues and the discussions about it on Hacker News and Reddit, extending the scenario in \S\ref{sec:scenario}.
In Task B, participants kept a reading group informed about new research on LLM agents by checking new submissions on arXiv, searching keywords on X, and following the posts of several researchers on X.
To ensure that all participants saw identical content, we captured static snapshots of each task's three sources at two time points before the study and served them in place of the live pages.
The later snapshot included newly posted items from those live pages, allowing participants to encounter real content updates between the two time points.
Each task consisted of two parts, and participants were free to use any of the three channels of \name{} in both parts:
\begin{itemize}
  \item \textbf{Part 1: Structured Configuration.} On the earlier snapshot, participants expressed three predefined changes as agent configurations. We chose these changes from the common monitoring criteria observed across individual and multiple sources in \autoref{tab:formative-tokens}. Specifically, the three changes required adjusting the timerange to match source update frequency, the topical focus to reflect source terminology, and the extracted fields to match available item details. We presented each change as a high-level goal in plain language so participants decided how to configure the agents, and we defined the intended token values in advance as the ground truth.
  \item \textbf{Part 2: Open-Ended Exploration.} On the later snapshot, without predetermined changes, participants freely explored the newly arrived content and reconfigured the agents as their interests shifted. This part examined how participants turned encountered content into configuration changes and whether the resulting configurations matched their stated intent.
\end{itemize}
To reduce learning effects, the order of the two systems and the assignment of the two tasks were counterbalanced across participants.

\textbf{Baseline.}
To compare \name{} fairly with prompt-based agent configuration, we developed a controlled baseline inside the same interface.
We designed this baseline for two reasons.
First, it reflects the prompt-based configuration workflow of commercial agent tools, for example ChatGPT Tasks, Manus, and OpenClaw.
Specifically, the baseline replaced each agent's PAS with a free-form prompt that participants edited in a text editor or revised through NL commands, reviewing the differences before saving.
Second, building the baseline inside the same interface kept Web Page Panel, the LLM, the static snapshots, the execution pipeline, and interaction logging consistent across conditions, avoiding extraneous interface differences and extra effort from switching tools.
The Supplementary Material compares the features of \name{} and the baseline against ChatGPT Tasks, Manus, and OpenClaw.
The baseline excluded the semantic bridge, Smart Actions, Coverage Lens, and change propagation because these mechanisms are built on PAS and cannot operate on free-form prompts.
In addition, we did not test separate ablation conditions because \name{} addresses \textbf{C1}--\textbf{C4} and \textbf{DG1}--\textbf{DG4} as an integrated workflow that removing individual mechanisms breaks.
Adding multiple ablated conditions in a within-subjects study also increases session duration and participant fatigue.
We therefore evaluated \name{} as an integrated system against the baseline, and used interaction logs, component ratings, and interview feedback to examine how each mechanism contributed within \name{}.

\begin{figure}[t]
  \centering
  \includegraphics[width=\columnwidth]{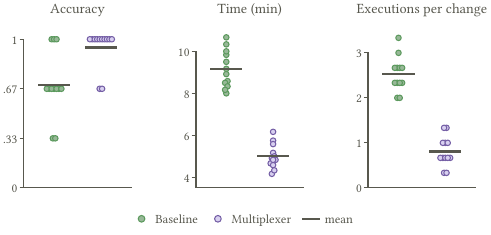}
  \caption{Task performance comparison between \name{} and the baseline on the three given changes, including configuration-level accuracy, total time, and number of executions per change. Each dot represents one participant, and the black line indicates the mean. Overall, participants using \name{} applied the changes more accurately, in less time, and with fewer executions (all Holm-corrected $p < 0.05$).}
  \Description{Three dot plots side by side comparing Multiplexer and the baseline on accuracy, total time, and executions per change. Each plot holds two columns of dots, the baseline on the left and Multiplexer on the right, one dot per participant, with a horizontal black line at the mean of each column; the two conditions are also distinguished by dot outline and fill. In the accuracy plot, the vertical axis runs from 0 to 1 with labeled ticks at .33, .67, and 1; baseline dots fall at .33, .67, and 1 with a mean near .69, while nearly all Multiplexer dots sit at 1, with two at .67, giving a mean near .94. In the time plot, the vertical axis is labeled in minutes and spans roughly 4 to 10; baseline dots spread from about 8 to 10.5 with a mean near 9.2, and Multiplexer dots cluster between about 4 and 6 with a mean near 5.0. In the executions plot, the vertical axis runs from 0 to 3; baseline dots spread from about 2 to 3.2 with a mean near 2.5, and Multiplexer dots fall between about 0.4 and 1.3 with a mean near 0.8. For time and executions the two columns do not overlap, with every Multiplexer value below every baseline value.}
  \label{fig:performance}
\end{figure}

\textbf{Procedure.}
The user study lasted about 90 minutes and was conducted through individual in-person meetings.
Prior to the user study, we briefly introduced the study procedure, gained consent from participants for screen and audio recording, and collected their background information through a questionnaire.
The user study consisted of a training session, two experiment sessions, each followed by a post-session questionnaire, and a post-study semi-structured interview.
During the training session, we first introduced the interface and interactions of \name{} and the baseline.
Participants were then required to configure agents for a sample objective with each system, until they felt familiar with it.
Each experiment session lasted around 30 minutes, during which participants completed one task with one system and thought aloud throughout.
After each experiment session, participants completed a post-session questionnaire consisting of the System Usability Scale (SUS)~\cite{brooke1996sus}, comparative items assessing the perceived effectiveness of the two systems (\autoref{fig:questionnaire-a}), and \name{}-specific items assessing the perceived helpfulness of its key components (\autoref{fig:questionnaire-b}).
The effectiveness and helpfulness items were rated on a five-point Likert scale, where 1 indicated ``strongly disagree'' and 5 indicated ``strongly agree''.
The study ended with a semi-structured interview, focusing on which system participants preferred and why, how they chose among editing a token, typing an NL command, and using a Smart Action, and the difficulties they encountered in expressing changes.

\textbf{Data Collection and Analysis.}
We logged all participant interactions with the agents and recorded screen activity and audio throughout each session.
For Part~1, we collected four performance measures on the three predefined changes: completion time, number of executions, configuration-level accuracy, and execution-level accuracy.
We recorded completion time from when participants received each change to when they completed it, and counted how many times they executed the agents before finishing.
We measured configuration-level accuracy as the proportion of the three changes whose final configuration matched the ground truth.
For \name{}, a configuration matched ground truth only if the target token held the exact intended value without unintended changes to other tokens.
For the baseline, two authors independently judged whether each prompt explicitly specified the intended timerange, topical boundary, or extracted fields without altering other criteria, achieving Cohen's $\kappa = 0.81$, and resolved disagreements through discussion.
To measure execution-level accuracy, we replayed all 72 final Part~1 multi-agent configurations, spanning 12 participants, two conditions, and three changes, with three source-specific agents per configuration.
For each configuration, we re-executed its agents offline on the saved earlier snapshots across three independent trials to account for LLM variability.
Two authors independently labeled ground-truth item sets in advance, achieving Cohen's $\kappa = 0.89$, and resolved disagreements through discussion.
We evaluated collected items against these sets using precision, recall, and F1, and for the \textit{schema} change we measured field-extraction accuracy as the proportion of target fields correctly extracted across the covered items.

For Part~2, we counted the open-ended changes each participant made and classified them by the six monitoring dimensions and compound filtering conditions.
We further coded the session recordings for whether each change originated from an encountered page item and matched think-aloud intent.
Across both parts of the study, we also analyzed channel usage, Coverage Lens activation, and acceptance and rejection of proposed changes from Smart Actions and change propagation.
We also coded the session recordings for cases where the LLM misinterpreted participants' NL commands when translating them into proposed token changes or prompt revisions.
From the post-session questionnaires, we collected ratings on the eight comparative statements, composite SUS scores, and the eight \name{}-specific component helpfulness ratings.
All authors independently open-coded the think-aloud and interview transcripts and collaboratively synthesized the qualitative findings.

To compare \name{} and the baseline on the quantitative measures above, we used paired t-tests when paired differences were approximately normal and Wilcoxon signed-rank tests otherwise.
For groups of related tests, we applied Holm--Bonferroni $p$-value adjustments separately to the four execution-level accuracy metrics and to the three Part~1 measures of configuration-level accuracy, completion time, and number of executions.
We applied the same adjustment to the nine questionnaire comparisons covering the eight comparative statements and the composite SUS score.
The number of Part~2 open-ended changes per participant was evaluated as a single test.
We report effect sizes as Cohen's $d_z$ for paired t-tests and matched-pairs rank-biserial correlation $r$ for Wilcoxon signed-rank tests, with full test statistics and bootstrap 95\% confidence intervals provided in the Supplementary Material.

\section{Results}\label{sec:results}
In this section, we report the quantitative study results (\S\ref{sec:quantitative}), participants' qualitative feedback (\S\ref{sec:qualitative}), and a technical evaluation of Coverage Lens preview reliability (\S\ref{sec:techeval}).

\subsection{Quantitative Results}
\label{sec:quantitative}

\subsubsection{Task Performance}
We evaluated task performance on the three given changes using execution-level accuracy, configuration-level accuracy, completion time, and the number of executions.
Across three independent replay trials of all 72 Part~1 multi-agent configurations, covering 12 participants, two conditions, and three changes, \name{} achieved higher item-collection F1 ($0.91 \pm 0.06$ for \name{} and $0.74 \pm 0.14$ for the baseline) and higher \textit{schema} field-extraction accuracy ($0.90 \pm 0.11$ and $0.69 \pm 0.21$).
Wilcoxon signed-rank tests show that both differences remain significant after correction ($p < 0.01$, $r = 0.95$ and $p < 0.05$, $r = 0.89$).
Consistent with these replay results, participants using \name{} achieved 36.0\% higher configuration-level accuracy ($0.94 \pm 0.13$ for \name{} and $0.69 \pm 0.22$ for the baseline; \autoref{fig:performance}), with a Wilcoxon signed-rank test confirming significance ($p < 0.05$, $r = 1.00$).
In the baseline, 11 of the 36 configurations across 9 participants were inaccurate, mostly because free-form prompts left part of the change implicit, for example omitting a topical boundary or requesting ``key details'' without naming fields.
\name{} also reduced total completion time by 45.5\% ($5.00 \pm 0.59$ minutes for \name{} and $9.17 \pm 0.89$ minutes for the baseline), with a paired t-test confirming significance ($t(11) = -18.18$, $p < 0.001$, $d_z = -5.25$).
Participants also executed the agents 68.1\% fewer times per change with \name{} ($0.81 \pm 0.33$ and $2.53 \pm 0.39$; Wilcoxon signed-rank test, $p < 0.01$, $r = -1.00$).
Detailed replay precision and recall are reported in the Supplementary Material, and trial-to-trial standard deviations across the three independent trials were all below $0.03$.

\subsubsection{Questionnaire Results}
\begin{figure*}[t]
  \centering
  \includegraphics[width=\textwidth]{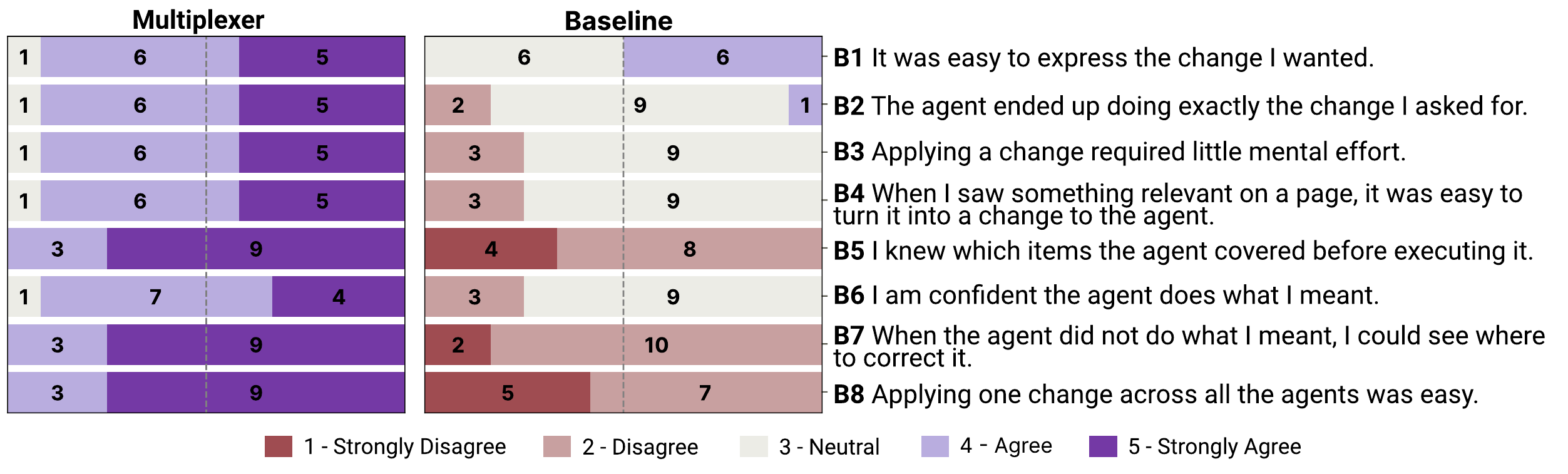}
  \caption{Participants' ratings on the perceived effectiveness of \name{} and the baseline, where 1 means {``strongly disagree''} and 5 means {``strongly agree''}. \name{} received significantly higher ratings than the baseline on all eight statements (all Holm-corrected $p < 0.05$).}
  \Description{Two diverging stacked bar charts, Multiplexer on the left and the baseline on the right, showing how 12 participants rated the same eight statements. Each row is one statement, with its label and text printed to the right of the two charts; each bar is divided into segments for the five response levels, from 1, strongly disagree, through 3, neutral, to 5, strongly agree, and each segment is annotated with the number of participants who gave that rating. A dashed vertical line marks the center of each bar. In the Multiplexer chart every bar lies entirely on the agree side: B1, B2, B3, and B4 each received 1 neutral, 6 agree, and 5 strongly agree; B5, B7, and B8 each received 3 agree and 9 strongly agree; B6 received 1 neutral, 7 agree, and 4 strongly agree. In the baseline chart the bars sit at neutral or on the disagree side: B1 received 6 neutral and 6 agree; B2 received 2 disagree, 9 neutral, and 1 agree; B3, B4, and B6 each received 3 disagree and 9 neutral; B5 received 4 strongly disagree and 8 disagree; B7 received 2 strongly disagree and 10 disagree; B8 received 5 strongly disagree and 7 disagree. The statements are B1, it was easy to express the change I wanted; B2, the agent ended up doing exactly the change I asked for; B3, applying a change required little mental effort; B4, when I saw something relevant on a page, it was easy to turn it into a change to the agent; B5, I knew which items the agent covered before executing it; B6, I am confident the agent does what I meant; B7, when the agent did not do what I meant, I could see where to correct it; B8, applying one change across all the agents was easy.}
  \label{fig:questionnaire-a}
\end{figure*}

\begin{figure*}[t]
  \centering
  \includegraphics[width=\textwidth]{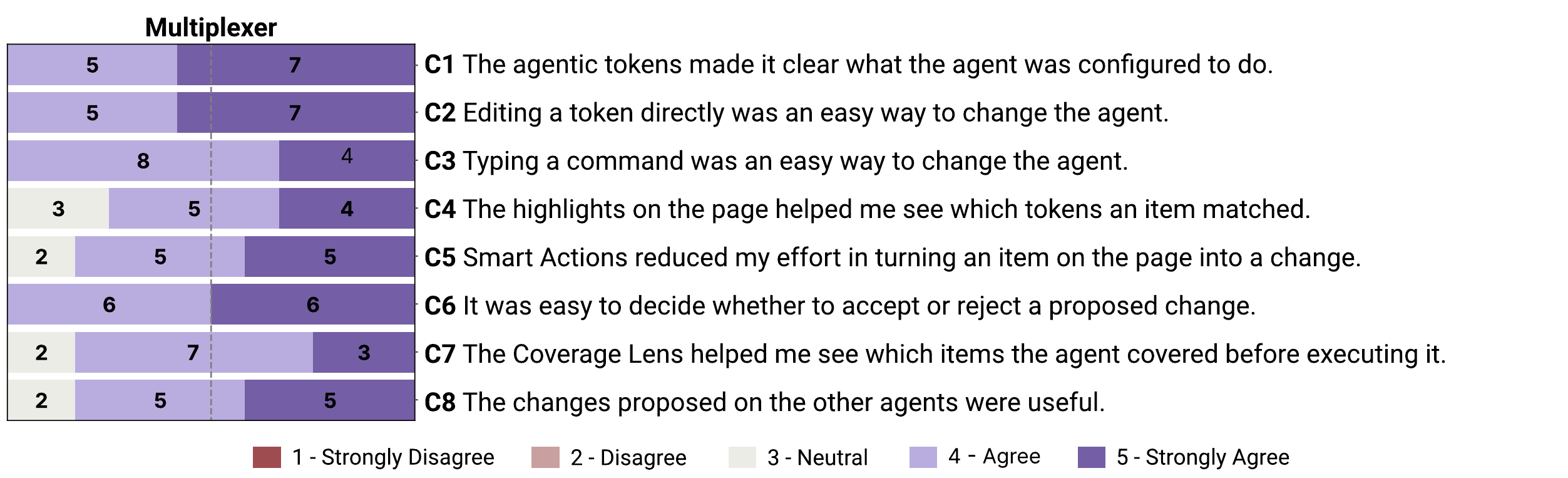}
  \caption{Participants' ratings on \name{}-specific items assessing the helpfulness of its key components, where 1 means {``strongly disagree''} and 5 means {``strongly agree''}.}
  \Description{One diverging stacked bar chart of 12 participants' ratings of eight Multiplexer-specific statements. Each row is one statement, with its label and text printed to the right of the bar; each bar is divided into segments for the five response levels, from 1, strongly disagree, through 3, neutral, to 5, strongly agree, and each segment is annotated with the number of participants who gave that rating. A dashed vertical line marks the center of each bar. No participant gave a rating of 1 or 2 on any statement, so every bar lies on the neutral-to-agree side. C1 and C2 each received 5 agree and 7 strongly agree; C3 received 8 agree and 4 strongly agree; C4 received 3 neutral, 5 agree, and 4 strongly agree; C5 received 2 neutral, 5 agree, and 5 strongly agree; C6 received 6 agree and 6 strongly agree; C7 received 2 neutral, 7 agree, and 3 strongly agree; C8 received 2 neutral, 5 agree, and 5 strongly agree. The statements are C1, the agentic tokens made it clear what the agent was configured to do; C2, editing a token directly was an easy way to change the agent; C3, typing a command was an easy way to change the agent; C4, the highlights on the page helped me see which tokens an item matched; C5, Smart Actions reduced my effort in turning an item on the page into a change; C6, it was easy to decide whether to accept or reject a proposed change; C7, the Coverage Lens helped me see which items the agent covered before executing it; C8, the changes proposed on the other agents were useful.}
  \label{fig:questionnaire-b}
\end{figure*}

We compared \name{} and the baseline on eight comparative statements (\autoref{fig:questionnaire-a}, B1--B8) and composite SUS scores using Holm--Bonferroni corrected Wilcoxon signed-rank tests, and summarized eight \name{}-specific component ratings (\autoref{fig:questionnaire-b}, C1--C8) as averages (\textit{Avg}).
Full test statistics and 95\% confidence intervals are in the Supplementary Material.

\textbf{Agent Specification and Configuration.}
Participants rated \name{} significantly higher than the baseline on all four statements.
Specifically, \name{} allowed them to express an intended change more easily (B1; $Avg = 4.33$ vs.\ $3.50$), have the agent perform the change they requested more closely (B2; $Avg = 4.33$ vs.\ $2.92$), apply a change with less mental effort (B3; $Avg = 4.33$ vs.\ $2.75$), and turn relevant content encountered on a page into a configuration change more easily (B4; $Avg = 4.33$ vs.\ $2.75$).
Each of these improvements was statistically significant after correction (all $p < 0.05$; $r = 0.84$ for B1 and $r = 1.00$ for B2--B4).

\textbf{Configuration Verification.}
Similarly, participants rated \name{} significantly higher on all three statements concerning their ability to inspect and verify an agent's configuration: they knew which items the agent would cover before execution (B5; $Avg = 4.75$ vs.\ $1.67$), were more confident that the agent behaved as intended (B6; $Avg = 4.25$ vs.\ $2.75$), and identified where to make a correction more easily when it did not (B7; $Avg = 4.75$ vs.\ $1.83$).
Each of these improvements was statistically significant after correction (all $p < 0.05$, all $r = 1.00$).

\textbf{Cross-Agent Coordination.}
Reflecting \name{}'s change propagation (\textbf{DG4}), participants found it significantly easier to apply one configuration change across multiple agents with \name{} than with the baseline (B8; $Avg = 4.75$ vs.\ $1.58$, $p < 0.01$, $r = 1.00$).

\textbf{Perceived Helpfulness of System Components.}
Participants also rated the key components of \name{} positively.
All 12 participants agreed or strongly agreed that the agentic tokens made the agent's current configuration clear (C1; $Avg = 4.58$) and that direct token editing provided an easy way to configure the agent (C2; $Avg = 4.58$).
Participants also rated NL commands positively as a way to configure an agent (C3; $Avg = 4.33$), and all participants agreed that deciding whether to accept or reject a proposed change was easy (C6; $Avg = 4.50$).
Smart Actions were also perceived positively: 10 out of 12 participants agreed or strongly agreed that they reduced the effort required to turn an item on the page into a configuration change (C5; $Avg = 4.25$).
The tags that Coverage Lens places on each item (C4; $Avg = 4.08$) and Coverage Lens as a whole (C7; $Avg = 4.08$) were also rated positively.
Finally, 10 out of 12 participants agreed or strongly agreed that the changes proposed for other agents were useful (C8; $Avg = 4.25$).

\textbf{System Usability.}
We assessed perceived usability using the System Usability Scale (SUS)~\cite{brooke1996sus}.
\name{} received a mean SUS score of 74.2, which falls within the {``acceptable''} range and is better than approximately 70\% of applications~\cite{bangor2008sus, sauro2016quantifying}.
The baseline received a significantly lower mean SUS score of 47.5 ($p < 0.05$, $r = 0.77$).
At the item level, \name{} achieved higher average ratings than the baseline on ease of use (Q3; $Avg = 4.08$ vs.\ $2.83$), function integration (Q5; $Avg = 4.00$ vs.\ $2.58$), and confidence in use (Q9; $Avg = 3.92$ vs.\ $2.50$).
Full usability ratings and statistical details are in the Supplementary Material.

\subsubsection{Usage Behavior Analysis}
Our analysis of the interaction logs and session recordings revealed how participants configured the agents in the two parts.

In the first part, participants applied the 36 given changes through all three channels when using \name{}: 17 by editing a token, 8 by typing an NL command, and 11 by using a Smart Action.
Smart Actions were used for the \textit{focus} and \textit{schema} changes, whose target items were visible on the page.
In this part, 7 out of 12 participants applied changes through all three channels, while P11 applied none through Smart Actions and P2, P4, P7, and P9 applied none through NL commands.
We observed a consistent pattern among these seven participants: they typically began with an NL command when a change spanned several agents, then edited tokens to adjust the details and executed the agents, and turned to Smart Actions when the items accumulated on the page.

In the second part, participants freely explored the later snapshot and configured the agents according to their own interests.
They applied more changes with \name{} than with the baseline ($3.58 \pm 0.90$ for \name{} and $1.75 \pm 0.75$ for the baseline per participant, or 43 and 21 in total).
The Wilcoxon signed-rank test suggests that the difference is statistically significant ($p < 0.01$, $r = 1.00$).
Two authors independently coded the session recordings for whether each open-ended change originated from a page item (Cohen's $\kappa = 0.91$) and matched think-aloud intent (Cohen's $\kappa = 0.81$), resolving disagreements through discussion.
With \name{}, 32 of the 43 changes (74.4\%) originated from an item encountered on the page, compared with 4 of 21 (19.0\%) with the baseline.
Among these 43 changes with \name{}, participants applied 11 through Smart Actions, 15 through direct token editing, 12 through NL commands, and 5 by accepting propagated changes.
Across both parts, participants used Smart Actions selectively, accepting 22 of the 29 proposed changes (11 in Part 1 and 11 in Part 2) and rejecting 7 that did not fit their intent.
Furthermore, 38 of the 43 changes with \name{} (88.4\%) matched stated intent, compared with 15 of 21 (71.4\%) with the baseline.

To assess how well the six monitoring dimensions in \autoref{tab:formative-tokens} covered open-ended reconfiguration, we classified all 64 Part~2 changes across both conditions.
Overall, 59 of the 64 changes, or 92.2\%, fell within these six dimensions, comprising 40 of the 43 changes with \name{} and 19 of the 21 changes with the baseline.
The remaining 5 changes involved compound filtering conditions, including 3 with \name{} and 2 with the baseline, and \name{} participants expressed all 3 through semantic-token annotations.
Among the 59 changes within the six dimensions, 6 of the 40 with \name{} and 3 of the 19 with the baseline spanned multiple dimensions.
Combining these multi-dimension changes with the compound filtering changes yielded 9 complex changes with \name{} and 5 with the baseline.
Among these complex changes, 7 of 9 with \name{} matched stated intent at 77.8\%, compared with 2 of 5 with the baseline at 40.0\%.

Across both parts, changes accepted by participants through Smart Actions or NL commands generated 17 proposed changes for other agents, and participants selectively accepted 9 changes that fit the target source and rejected 8 that did not suit other sources.

9 out of 12 participants (except P3, P8, and P10) activated Coverage Lens to inspect the effects of a proposed change before executing the agent.
The remaining three participants did not use Coverage Lens because they considered their token changes straightforward and were confident in the expected effects.

Across both parts of the study, we also examined cases where the LLM misinterpreted a participant's NL command when translating it into a proposed token change in \name{} or a prompt revision in the baseline.
Two authors independently coded the session recordings for these translation errors, achieving Cohen's $\kappa = 0.86$, and resolved disagreements through discussion.
Such misinterpretations occurred 3 times with \name{} and 8 times with the baseline.
With \name{}, participants noticed and corrected all 3 cases after inspecting the tokens or Coverage Lens, whereas 3 of the 8 baseline cases went unnoticed.

\subsection{User Feedback}
\label{sec:qualitative}
This section presents participants' qualitative feedback about the advantages and limitations of \name{}.
Overall, 10 out of 12 participants (except P3 and P10) preferred \name{} to the baseline, the same ten who gave it the higher SUS score.

\textbf{The token structure of PAS allows users to locate and edit an agent's configuration easily.}
10 out of 12 participants (except P3 and P10) appreciated that the six tokens let them immediately identify what to edit, whereas the baseline required reading the entire prompt to locate the clause.
For example, P4 noted that \textit{``I saw the six tokens and knew the time range was the one I needed, so I just clicked on it and changed it.''}
Similarly, P7 mentioned, \textit{``With the prompt I had to scroll through the whole thing to find where the time range was mentioned, and I wasn't sure if changing that sentence would break something else.''}
Despite the advantages, P3 and P10 found the token structure restrictive for compound conditions: the \textit{focus} token takes a list of terms, whereas they wanted a condition that combined several criteria.
As P3 explained, \textit{``I wanted to write a complex condition about which issues to include, and the focus field didn't feel like enough space.''}
P3 therefore kept the terms in the \textit{focus} value and wrote the combined conditions in its annotation (\S\ref{sec:pas}).

\textbf{Smart Actions allow users to turn relevant content encountered while browsing into configuration changes.}
9 out of 12 participants (except P3, P8, and P10) appreciated that Smart Actions allowed them to turn items they encountered on the page into changes they had not planned in advance.
P9 noted that \textit{``I saw an issue about a memory leak and right-clicked it, and the system proposed adding it to the focus. I must accept.''}
In contrast, with the baseline, participants had to interrupt browsing, switch to the text editor, and describe what they had just seen.
As P1 explained, \textit{``In the prompt version I had to remember what I saw and then describe it from scratch, so half the time I just didn't bother.''}
However, 4 participants (P1, P4, P7, and P9) mentioned that Smart Actions sometimes proposed a change that was close to their intent but did not match it precisely.
For instance, P7 received a proposed change to the \textit{focus} token when they instead wanted to edit the \textit{schema} based on that web element; they therefore rejected the proposed change and edited the \textit{schema} token directly.

\textbf{Coverage Lens allows users to verify and diagnose a configuration change before executing the agent.}
7 out of the 9 participants who activated Coverage Lens appreciated that it allowed them to see which items a change covered before executing the agent.
As P4 noted, \textit{``I turned on the lens and saw that three stories I cared about were greyed out with `older than 24 hours'. That told me I needed to widen the time range.''}
In contrast, 8 out of 12 participants described a trial-and-error process with the baseline: they edited the prompt, executed the agent, inspected the collected items, and then revised the prompt again when the results were not as expected.
As P5 said, \textit{``I kept running the agent to see if my edit worked, and half the time I had to go back and change the prompt again.''}
Moreover, when an agent did not behave as intended, participants noted that they saw the erroneous value directly in the token, typically a term in \textit{focus}, and corrected it in one edit with \name{}.
With the baseline, however, they noticed such cases only from the collected items; as P7 noted, \textit{``In the prompt version, the output was wrong but I didn't know which sentence to fix.''}

\textbf{Change propagation allows users to configure multiple agents at once.}
Participants appreciated that, after they typed an NL command or used a Smart Action on one agent, \name{} proposed the same change on the other agents.
For example, P11 mentioned that, after typing an NL command for the time range, \textit{``I changed the time range on the tracker and the system asked if I wanted the same change on the other two agents, so I didn't have to do it three times.''}
Similarly, P6 noted, after adding a term to the \textit{focus}, \textit{``I added a focus term on the GitHub agent and it immediately showed up as a proposal on the other two and I accepted both. If I'd had to type it into three prompts by myself, I probably would have worded it differently each time.''}
In contrast, with the baseline, participants had to edit the same clause in each of the three prompts.
As P4 explained, \textit{``I had to change the same thing three times, once in each prompt. By the third one I copied the sentence directly from the first, but I still had to find where to paste it.''}
Participants also appreciated reviewing propagated changes per agent, adopting a change selectively when it suited one source and rejecting it when it did not fit another.
For example, after noticing several issues about model inference bottlenecks in browser-use, P5 added ``model inference'' to the \textit{focus} of the GitHub Issues agent to follow the related issues.
When \name{} propagated the term to the Hacker News agent, P5 rejected it, explaining that discussions on Hacker News rarely reach such implementation details.

\textbf{Participants chose the configuration channel by the kind of change.}
Participants tended to edit tokens directly when the desired value came from predefined options, for example \textit{timerange} and \textit{limit}.
As P2 explained, \textit{``It's a dropdown, with it I can pick the one I want so I don't need type anything.''}
For changes to the \textit{focus}, participants more often typed an NL command, since a topic boundary is easier to state in a sentence than as a list of terms.
When a specific item encountered while browsing led to a change, participants instead tended to use a Smart Action to initiate it from that item.
Participants also switched channels when a proposed change did not match their intent: three participants who rejected the change proposed from their NL command (P2, P6, and P10) each edited the token directly.
As P10 commented, \textit{``I said `focus on crashes only' and it tried to remove all other focus terms, but I only wanted to add an emphasis, so I rejected it and edited the token directly.''}

\subsection{Technical Evaluation}
\label{sec:techeval}
To assess Coverage Lens preview reliability, we evaluated the three Part 1 target configurations on each of the six source snapshots from Tasks A and B, totaling 18 configurations across 165 page items.
Before viewing any previews or execution outputs, two authors independently labeled ground-truth item coverage for every configuration on each snapshot (Cohen's $\kappa = 0.89$) and resolved disagreements through discussion.
Since every target PAS specifies values for all three Attention tokens, the authors checked every item on each snapshot against the target \textit{timerange}, \textit{limit}, and \textit{focus} values.
For example, on the GitHub Issues snapshot under a 7-day \textit{timerange} and ``browser crashes'' \textit{focus}, an item was labeled covered only when it fell within 7 days, ranked within the \textit{limit}, and reported a browser crash.
To account for LLM variability, we repeated both Coverage Lens previewing and the corresponding agent execution across three independent trials for each configuration.
Testing three configurations per snapshot across all 165 page items yielded 495 item evaluations per trial.
Against the ground-truth labels, Coverage Lens achieved an overall F1 score of $0.91 \pm 0.05$ (\autoref{tab:techeval}).
Furthermore, on $95.8\% \pm 1.7\%$ of page items, Coverage Lens's preview matched whether the agent actually collected the item, and disagreements on the remaining 4.2\% occurred mainly on borderline topical items under \textit{focus}.

\begin{table}[t]
  \caption{Per-token and overall item-coverage accuracy of Coverage Lens previews against ground-truth labels across 18 configurations and three trials (mean $\pm$ SD).}
  \label{tab:techeval}
  \small
  \begin{tabular}{@{}lccc@{}}
  \toprule
  Attention Token & Precision & Recall & F1 \\
  \midrule
  \textit{timerange} & $0.97 \pm 0.03$ & $0.96 \pm 0.04$ & $0.96 \pm 0.03$ \\
  \textit{limit} & $0.99 \pm 0.02$ & $0.99 \pm 0.02$ & $0.99 \pm 0.02$ \\
  \textit{focus} & $0.91 \pm 0.05$ & $0.90 \pm 0.06$ & $0.90 \pm 0.05$ \\
  \midrule
  Overall coverage & $0.93 \pm 0.04$ & $0.89 \pm 0.06$ & $0.91 \pm 0.05$ \\
  \bottomrule
  \end{tabular}
\end{table}

\section{Discussion}\label{sec:discussion}

\subsection{Design Implications}

\textbf{Using structured representations as a shared basis for agent configurations.}
In \name{}, PAS turns the six recurring monitoring dimensions (\autoref{tab:formative-tokens}) into inspectable, editable tokens that helped participants quickly locate where to make changes.
NL commands and Smart Actions translate into PAS changes, while verification and cross-agent coordination refer to the same configuration state.
Future systems could similarly derive structured specifications from recurring dimensions of agent behavior, giving users direct access to configurations while establishing a shared representation across interaction and support mechanisms~\cite{satyanarayan2016vega, cao2025generative}.

\textbf{Balancing structural support and expressive flexibility in agent specifications.}
Participants valued PAS because its explicit tokens make configurations easy to inspect and edit.
However, its six predefined dimensions constrain what users can express directly.
Although 59 of 64 open-ended changes (92.2\%) fell within these six dimensions, the remaining changes and our formative findings also revealed needs that the current structure does not fully accommodate, such as cross-item comparisons.
This trade-off is central to structured specifications: constrained structures improve legibility and manipulability, whereas flexible representations accommodate broader needs at the cost of added complexity.
Future systems could therefore adopt extensible, adaptive specifications that preserve explicit organization without fixing every dimension in advance~\cite{vaithilingam2024dynavis}.
For example, systems could offer composable filtering rules for compound criteria, users could introduce new tokens as needs emerge, and rarely used dimensions could remain hidden until relevant.

\textbf{Supporting agent configuration through complementary interaction channels.}
In our study, different interaction channels suited distinct configuration needs.
Participants tended to edit PAS tokens directly for explicit parameters, for example \textit{timerange} or \textit{limit}; use NL commands for semantic or multi-agent changes; and use Smart Actions when needs arose from encountered content.
For NL commands and Smart Actions, \name{} translated higher-level intent into proposed PAS changes that participants could inspect and refine through direct token editing.
Future configurable agent interfaces should therefore provide complementary channels for different levels of specificity and configuration contexts~\cite{xie2025datawink}.
They should also let users move fluidly between channels, from expressing high-level intent in natural language to refining the configuration through direct manipulation.

\textbf{Supporting in-situ, pre-execution verification of configuration changes.}
Users often verify agent configurations only after execution by inspecting collected outputs away from the monitored page.
\name{} supports earlier verification through the semantic bridge, which maps Attention tokens to page items, and Coverage Lens, which previews item coverage before full execution.
In our study, participants executed agents less often with \name{} than with the baseline, which required post-execution inspection of collected items.
Participants who activated Coverage Lens verified and iteratively refined configurations before execution until coverage matched their intent.
Future configurable agents should provide in-situ, pre-execution feedback on configuration changes, reducing executions made solely for verification while keeping feedback grounded in the monitored page.

\subsection{Limitations and Future Work}
Our work highlights several limitations and directions for future research.
First, Coverage Lens previews item coverage only on the current page and cannot predict what the agent will collect after future updates.
Extending Coverage Lens to recent page versions could show how a change takes effect as a source updates.
Second, \name{} relies on the LLM both to translate user actions into proposed PAS changes and to judge item coverage during previews and execution.
Although Coverage Lens achieved high accuracy and execution agreement (\S\ref{sec:techeval}), shared LLM errors can still affect both preview and execution.
Translation errors can also go unnoticed when users accept proposed changes without inspecting coverage.
Future iterations could highlight borderline items with low model confidence and automatically activate Coverage Lens whenever a proposed change alters item coverage.
Third, adding monitored sources increases LLM call volume, and longer pages increase semantic bridge latency.
Future iterations could reduce this overhead by splitting long pages into item batches and reusing semantic-bridge mappings for unchanged tokens.
Fourth, \name{} currently monitors web pages only; extending this approach to other platforms, for example mobile applications, could let users follow one objective across all their sources.
Finally, we evaluated \name{} with two time-separated snapshots that captured actual content updates from real sources under controlled conditions.
While the second part examined open-ended reconfiguration, the controlled first part focused on single-dimension changes within the six monitoring dimensions.
We therefore scope our empirical evidence to single-session reconfiguration across two time points.
Extended use over weeks may introduce challenges beyond a single session, including drifting objectives, accumulated or conflicting criteria, and structural changes to monitored sources.
In the future, we hope to study \name{} through longitudinal deployments with live, evolving sources and broader monitoring tasks.

\section{Conclusion}
This paper presents \name{}, an agentic browser for configuring web agents that support standing information needs across multiple web sources.
Grounded in a formative study with eight participants, \name{} represents each agent through a six-token Parametric Agent Specification (PAS) and supports direct token editing, NL commands, Smart Actions, Coverage Lens previews, and cross-agent change propagation.
A within-subjects study with 12 participants showed that \name{} yielded higher configuration-level and execution-level accuracy, shorter completion times, and fewer executions per change than a prompt-based baseline.
Participants also reported stronger support for reconfiguration during browsing, pre-execution verification, and cross-agent coordination.
We hope this work encourages configuring web agents directly on the pages they monitor as users' interests evolve.

\section*{Disclosure of Generative AI Use}
In developing \name{}, we used an AI coding agent to implement parts of the system from our specifications; the authors reviewed, tested, and revised all generated code.

\begin{acks}
This work is supported in part by the Natural Sciences and Engineering Research Council of Canada (NSERC) Discovery Grant \#RGPIN-2020-03966 and the Canada Foundation for Innovation (CFI) John R. Evans Leaders Fund (JELF) \#42371. Part of the work was conducted during Xiang Li's internship at Microsoft Research Asia (MSRA).
\end{acks}

\bibliographystyle{ACM-Reference-Format}
\bibliography{references}

\clearpage
\onecolumn
\appendix
\noindent\textit{This appendix contains the Supplementary Material referenced in the main paper.}
\section{LLM Prompts and Output Schemas}
\label{sec:supp-prompts}

\name{} uses the LLM for six functions: (1) composing the PAS of each agent from the user's monitoring objective; (2) translating an NL command into proposed token changes; (3) building the semantic bridge between the Attention tokens and the items on the page; (4) generating the proposed changes of Smart Actions for a right-clicked element; (5) propagating an accepted change to the agents of the other sources; and (6) executing an agent by deciding which page items the PAS covers and extracting the schema fields from them.
Every call goes to gpt-5.4-nano through the OpenAI Responses API with a JSON schema enforced on the output.
One system prompt is shared by all six calls and is shown once; each function then gives its user message and its output schema, verbatim from the implementation.
Placeholders written \texttt{\{\{like\_this\}\}} are filled at run time with the value the surrounding text names.

\subsection{System prompt}

\begin{promptbox}
You are the reasoning engine inside Multiplexer, an agentic browser for standing web monitoring. A user objective fans out into source-bound agents. Each agent is configured by a PAS sentence — a natural-language sentence containing editable tokens written as [tokenId:display text].

Token model:
- "parametric" tokens have a closed value space (an options list). Proposed values MUST be chosen from the options list when one is provided.
- "semantic" tokens have an open value space (free text) and may carry a natural-language annotation.
- The six agentic tokens, in three aspects. Provenance: source (the list URL the agent reads), order (the list view it reads them in). Attention: timerange (how recent an item must be), limit (how many items from the top of the list the agent takes), focus (the topic terms an item must match). Collect: schema (the fields extracted from each item).
- Parametric tokens: order, timerange, limit. Semantic tokens: source, focus, schema.

You always answer with strict JSON matching the requested schema — no prose, no markdown fences, no comments. Be precise and conservative: never invent token ids, never propose a value identical to the current one, and prefer returning fewer, higher-confidence results.
\end{promptbox}

A PAS is serialized into the prompts below as its sentence plus, per token, the token's \texttt{id}, \texttt{label}, \texttt{nature} and \texttt{value}, with the \texttt{options} list for a parametric token and the \texttt{annotation} for a semantic one. An objective is serialized as its title, its description, and the name and URL of each of its agents.

\subsection{Function 1: Composing the PAS of each agent from the user's monitoring objective}

\begin{promptbox}
Decompose the user's monitoring objective into 1-5 web agents. Each agent watches ONE public web source relevant to the objective and is fully specified by the six agentic tokens.

User objective:
"""{{objective}}"""

For each agent return:
- name: the web source's display name, FEWER THAN 3 WORDS (hard constraint).
- url: the concrete listing URL the agent reads (real, public) — the value of the source token.
- order: the list view the agent reads that URL in, named as the source itself names it (e.g. "Newest", "Top", "Latest", "Most commented").
- orderOptions: every list view that source offers, including the one above — the options list of the order token.
- timerange: one of "24h" | "48h" | "7d" | "30d".
- limit: one of 10 | 25 | 50 | 100 — how many items from the top of the list the agent takes.
- focus: the topic terms an item must match, as a short comma-separated keyword list.
- annotation: the precision or exclusion the keyword list alone cannot carry, or "" when the keyword list is enough on its own.
- schema: 2-5 short field names to extract from each item (e.g. "title","author","date").
- rationale: one sentence on why this source serves the objective.

Every token value must suit this particular source: choose order from the views that source actually offers, and schema from the fields its items actually carry. Prefer sources that genuinely cover the objective; do not pad the list.
\end{promptbox}

\begin{promptbox}
{
  "type": "object",
  "required": ["agents"],
  "additionalProperties": false,
  "properties": {
    "agents": {
      "type": "array",
      "minItems": 1,
      "maxItems": 5,
      "items": {
        "type": "object",
        "required": ["name", "url", "order", "orderOptions", "timerange",
                     "limit", "focus", "annotation", "schema", "rationale"],
        "properties": {
          "name": { "type": "string", "minLength": 1 },
          "url": { "type": "string", "minLength": 1 },
          "order": { "type": "string", "minLength": 1 },
          "orderOptions": { "type": "array", "minItems": 1, "maxItems": 8,
                            "items": { "type": "string", "minLength": 1 } },
          "timerange": { "enum": ["24h", "48h", "7d", "30d"] },
          "limit": { "enum": [10, 25, 50, 100] },
          "focus": { "type": "string", "minLength": 1 },
          "annotation": { "type": "string" },
          "schema": { "type": "array", "minItems": 2, "maxItems": 5,
                      "items": { "type": "string", "minLength": 1 } },
          "rationale": { "type": "string" }
        }
      }
    }
  }
}
\end{promptbox}

The PAS sentence itself is filled from the fixed template \texttt{Tracking \{focus\} on \{source\}, ordered by \{order\}, within a limit of \{limit\} items, extracting \{schema\}, over the \{timerange\}}, with an optional \texttt{(\{annotation\})} clause after \texttt{\{focus\}} when present.
Function 1 initializes agents from default options (\texttt{24h}--\texttt{30d}, \texttt{10}--\texttt{100}), while users can select the full option set in Table~2 of the paper.

\subsection{Function 2: Translating a natural-language command into proposed token changes}

Called once for a command addressed to one agent with "@", and once per agent for an untargeted command.

\begin{promptbox}
The user typed a natural-language command to reconfigure an agent.

Objective context:
{{objective_context_json}}

Current PAS configuration:
{{serialized_tokens_json}}

User command:
"""{{command}}"""

Interpret the command as zero or more proposed token changes for this agent:
- targetTokenId MUST be one of the token ids above.
- For a parametric token (order, timerange, limit) pick proposedValue from that token's options list.
- For a semantic token (source, focus, schema) write proposedValue in that token's own form: a URL for source, a comma-separated keyword list for focus, a list of field names for schema.
- Skip a change that would leave the token at its value above.
- Write the change in the terms this agent's own source uses, not the words of the command, when the two differ.

If the command asks for nothing this agent can change, return an empty proposals array. Each proposal needs a one-sentence reasoning grounded in the command.
\end{promptbox}

\begin{promptbox}
{
  "type": "object",
  "required": ["proposals"],
  "additionalProperties": false,
  "properties": {
    "proposals": {
      "type": "array",
      "maxItems": 6,
      "items": {
        "type": "object",
        "required": ["targetTokenId", "proposedValue", "reasoning"],
        "properties": {
          "targetTokenId": { "type": "string" },
          "proposedValue": { "anyOf": [{ "type": "string" }, { "type": "number" }] },
          "reasoning": { "type": "string", "minLength": 1 }
        }
      }
    }
  }
}
\end{promptbox}

\subsection{Function 3: Building the semantic bridge between the Attention tokens and the items on the page}

Called on page load and again whenever a token value changes. The page DOM is pruned to one line per element, each addressable by an \texttt{e<n>} reference. The items a token excludes are the complement of the items it includes.

\begin{promptbox}
Compute the semantic bridge: for each Attention token below, identify the page items its current value includes.

Attention tokens:
{{attention_tokens_json}}

Page DOM (pruned; each line is one element, addressable by its e<n> ref; indentation shows nesting; quoted trailing text is the element's own text):
"""
{{pruned_dom}}
"""

Anchor to the page's PRIMARY repeating content items — the issues, posts or rows the page exists to list, the largest repeated structure with titles, timestamps and authors. NEVER match site chrome: navigation menus, headers, footers, sidebars, marketing copy.

Return the items each token includes, one leaf element per item:
- timerange: the per-item timestamp element of every item whose displayed age falls INSIDE the window.
- limit: the per-item title element of the first N items in display order — exactly N of them, fewer only if the page lists fewer.
- focus: the per-item title or label element whose text matches the focus value, one per matching item. When the focus value carries a "leave out:" part, an item matching anything named there is not included, whatever else it matches.

focus is semantic matching, not string matching: synonyms, concrete instances and clear consequences of the focus value all qualify — focus "browser crashes" matches "app freezes on window.open", focus "payment failures" matches "Checkout charge declined twice". Exclude items whose only connection is the page's general subject. Be selective but not timid, and when nothing matches, return the token with an empty leaves array — that is a valid answer meaning "no items match".

Each leaf needs:
- ref: the e<n> ref of the element (must exist in the DOM above; pick the SMALLEST element that carries the text, not a container).
- value: the element's literal text, copied verbatim from the DOM above (used to re-locate and validate the element). Do NOT include the listing's surrounding quote marks and NEVER shorten or elide the text with "..." — copy the full text exactly as listed.
- elementType: one of "temporal","tag","quantity","identity","title","link","content".
\end{promptbox}

\begin{promptbox}
{
  "type": "object",
  "required": ["tokens"],
  "additionalProperties": false,
  "properties": {
    "tokens": {
      "type": "array",
      "maxItems": 3,
      "items": {
        "type": "object",
        "required": ["tokenId", "leaves"],
        "properties": {
          "tokenId": { "enum": ["timerange", "limit", "focus"] },
          "leaves": {
            "type": "array",
            "maxItems": 100,
            "items": {
              "type": "object",
              "required": ["ref", "value", "elementType"],
              "properties": {
                "ref": { "type": "string" },
                "value": { "type": "string", "minLength": 1 },
                "elementType": {
                  "enum": ["temporal", "tag", "quantity", "identity",
                           "title", "link", "content"]
                }
              }
            }
          }
        }
      }
    }
  }
}
\end{promptbox}

\subsection{Function 4: Generating the proposed changes of Smart Actions for a right-clicked element}

The menu's header, the Attention tokens whose values include the right-clicked item, is read from the semantic bridge rather than from this call.

\begin{promptbox}
The user right-clicked an element on the tracked webpage. Propose contextual token modifications ("smart actions") anchored to that element.

Objective context:
{{objective_context_json}}

Current PAS configuration:
{{serialized_tokens_json}}

Right-clicked element:
{{element_json}}

Propose up to 3 actions, and exactly one exclude proposal. Rules:
- Each action edits exactly one existing token (tokenId from the PAS above). Prefer the relatedTokens when they fit.
- proposedValue must differ from the token's current value; for a parametric token choose from that token's options list.
- For a semantic token, derive proposedValue from the element's actual text (e.g. right-clicking a label "regression" → focus "regression").
- label is a short imperative UI caption (max ~5 words). reasoning is one grounded sentence.
- exclude: always return one, whatever was right-clicked. Name the topic of the element in the user's own terms, then return as proposedValue the focus token's ENTIRE new value — its current value, followed by "; leave out: " and that topic (current focus "browser crashes, Chrome 145" on an issue about a highlight badge overlapping → "browser crashes, Chrome 145; leave out: badge overlap"). It is an ordinary focus candidate; the menu supplies its caption.
\end{promptbox}

\texttt{\{\{objective\_context\_json\}\}} includes the objective metadata, the configurations of the objective's other agents, and recent configuration changes. \texttt{\{\{element\_json\}\}} carries the element's tag, its text content trimmed to 200 characters, its \texttt{id}, \texttt{class}, \texttt{href}, \texttt{datetime}, \texttt{title}, \texttt{role} and \texttt{aria-label} attributes each cut to 120 characters, the bridge's classification of it, and the token ids the bridge associates with it.

\begin{promptbox}
{
  "type": "object",
  "required": ["actions", "exclude"],
  "additionalProperties": false,
  "properties": {
    "actions": {
      "type": "array",
      "maxItems": 3,
      "items": {
        "type": "object",
        "required": ["tokenId", "label", "proposedValue", "reasoning"],
        "properties": {
          "tokenId": { "type": "string" },
          "label": { "type": "string", "minLength": 1 },
          "proposedValue": { "anyOf": [{ "type": "string" }, { "type": "number" }] },
          "reasoning": { "type": "string", "minLength": 1 }
        }
      }
    },
    "exclude": {
      "type": "object",
      "required": ["proposedValue", "reasoning"],
      "additionalProperties": false,
      "properties": {
        "proposedValue": { "type": "string", "minLength": 1 },
        "reasoning": { "type": "string", "minLength": 1 }
      }
    }
  }
}
\end{promptbox}

\subsection{Function 5: Propagating an accepted change to the agents of the other sources}

Called when a change proposed by a Smart Action or a natural-language command is accepted. A token edited directly in the Agent Configuration Panel stays with its agent and makes no call.

\begin{promptbox}
A change was accepted on one agent of this objective. Propose the corresponding change for each sibling agent, adapted to that agent's own source.

Objective context:
{{objective_context_json}}

Accepted change:
{{accepted_change_json}}

The agent it was accepted on:
{{origin_pas_json}}

The sibling agents:
{{siblings_pas_json}}

For each sibling agent propose at most one change, or none at all:
- agentId MUST be one of the sibling agent ids above, and targetTokenId a token id of that sibling's own PAS — normally the same token the change was accepted on.
- Adapt the value to the sibling's source instead of copying it. The same intent is written with the terms, views and field names that source uses: a focus accepted as "PR review" on a code host may be "code review" on a discussion forum, an order accepted as "Newest" may be "Latest", a schema field "stars" may have no counterpart at all.
- For a parametric token pick proposedValue from that sibling's own options list.
- proposedValue must differ from that sibling's current value for the token.
- Propose nothing for a sibling whose source cannot express the change, or where the change would not serve the objective on that source. Returning no proposal for a sibling is a valid and common answer.

Each proposal needs a one-sentence reasoning saying what it carried over and what it adapted.
\end{promptbox}

\texttt{\{\{accepted\_change\_json\}\}} carries the token id and label, the previous and accepted values, and whether the change came from a Smart Action or a natural-language command. \texttt{\{\{siblings\_pas\_json\}\}} is one serialized PAS per sibling agent, each prefixed with that agent's id, name and URL.

\begin{promptbox}
{
  "type": "object",
  "required": ["proposals"],
  "additionalProperties": false,
  "properties": {
    "proposals": {
      "type": "array",
      "maxItems": 8,
      "items": {
        "type": "object",
        "required": ["agentId", "targetTokenId", "proposedValue", "reasoning"],
        "properties": {
          "agentId": { "type": "string" },
          "targetTokenId": { "type": "string" },
          "proposedValue": { "anyOf": [{ "type": "string" }, { "type": "number" }] },
          "reasoning": { "type": "string", "minLength": 1 }
        }
      }
    }
  }
}
\end{promptbox}

\subsection{Function 6: Executing an agent by deciding which page items the PAS covers and extracting the schema fields}

Called once per collection run. The runtime opens the source token's URL in the view the order token names and cuts the page into its repeating items before the call; the model then decides coverage and extracts in one pass.

\begin{promptbox}
Collect from this page the items the agent's specification covers, and extract the schema fields from each.

PAS configuration:
{{serialized_tokens_json}}

Page items, in the page's current display order:
{{page_items_json}}

Decide coverage first, then extract.

An item is covered only when it passes ALL THREE Attention tokens:
- timerange: the item's date falls inside the window.
- limit: the item's position is within the first N items of the list above.
- focus: the item's content matches the focus value, semantically rather than by string match, narrowed further by the focus annotation when one is present. When the focus value carries a "leave out:" part, an item matching anything named there is not covered, whatever else it matches.

Return one entry per COVERED item, in the page's display order. An item that fails any one of the three is omitted.

Each entry needs:
- itemIndex: the item's index in the list above, so the collected item can be traced back to the page.
- fields: one key per field name in the schema token, and no other keys. Every value is copied from that item's own text — never inferred, never carried over from another item, never fabricated. Use null for a field the item does not carry.

An empty items array is a valid answer when the page lists nothing the specification covers.
\end{promptbox}

\begin{promptbox}
{
  "type": "object",
  "required": ["items"],
  "additionalProperties": false,
  "properties": {
    "items": {
      "type": "array",
      "maxItems": 100,
      "items": {
        "type": "object",
        "required": ["itemIndex", "fields"],
        "additionalProperties": false,
        "properties": {
          "itemIndex": { "type": "integer", "minimum": 0 },
          "fields": { "type": "object" }
        }
      }
    }
  }
}
\end{promptbox}

\section{Questionnaires and Usability Ratings}
\label{sec:supp-questionnaire}

The post-study questionnaire had three blocks.
Block A, completed once at the start of the study, collected background information: age, sex, occupation and field, monitoring frequency (1 = never, 5 = daily), familiarity with LLM-based agents, and familiarity with writing prompts (1 = not at all, 5 = extremely).
Block B was completed after each session, once for \name{} and once for the baseline, and Block C after the \name{} session only.
Blocks B and C were rated on a five-point scale (1 = strongly disagree, 5 = strongly agree); their statements are listed in \autoref{tab:supp-statements}.
The System Usability Scale (SUS)~\cite{brooke1996sus} was also completed after each session; \autoref{tab:supp-sus} reports the descriptive per-item averages for both systems, and \autoref{tab:supp-stats} reports the complete statistical analysis with Holm--Bonferroni corrections, effect sizes, and bootstrap 95\% confidence intervals.

\begin{table}[h]
  \caption{Statements of Blocks B and C of the post-study questionnaire. Block B was rated for both systems; Block C for \name{} only.}
  \label{tab:supp-statements}
  \small
  \begin{tabularx}{\linewidth}{l X}
  \toprule
  \multicolumn{2}{l}{\textbf{Block B: comparative statements}} \\
  \midrule
  B1 & It was easy to express the change I wanted. \\
  B2 & The agent ended up doing exactly the change I asked for. \\
  B3 & Applying a change required little mental effort. \\
  B4 & When I saw something relevant on a page, it was easy to turn it into a change to the agent. \\
  B5 & I knew which items the agent covered before executing it. \\
  B6 & I am confident the agent does what I meant. \\
  B7 & When the agent did not do what I meant, I could see where to correct it. \\
  B8 & Applying one change across all the agents was easy. \\
  \midrule
  \multicolumn{2}{l}{\textbf{Block C: statements on the mechanisms of \name{}}} \\
  \midrule
  C1 & The agentic tokens made it clear what the agent was configured to do. \\
  C2 & Editing a token directly was an easy way to change the agent. \\
  C3 & Typing a command was an easy way to change the agent. \\
  C4 & The highlights on the page helped me see which tokens an item matched. \\
  C5 & Smart Actions reduced my effort in turning an item on the page into a change. \\
  C6 & It was easy to decide whether to accept or reject a proposed change. \\
  C7 & The Coverage Lens helped me see which items the agent covered before executing it. \\
  C8 & The changes proposed on the other agents were useful. \\
  \bottomrule
  \end{tabularx}
\end{table}

\begin{table}[h]
  \caption{Descriptive per-item SUS ratings (1 = strongly disagree, 5 = strongly agree; averages over the 12 participants) for \name{} and the baseline. Even-numbered items are negatively worded, so a lower rating is better. Composite SUS scores: \name{} 74.2 and baseline 47.5 (Holm-corrected $p = 0.026$, $r = 0.77$).}
  \label{tab:supp-sus}
  \small
  \begin{tabularx}{\linewidth}{l X r r}
  \toprule
  & Item & \name{} & Baseline \\
  \midrule
  Q1 & I think that I would like to use this system frequently. & 3.92 & 2.58 \\
  Q2 & I found the system unnecessarily complex. & 2.00 & 3.00 \\
  Q3 & I thought the system was easy to use. & 4.08 & 2.83 \\
  Q4 & I think that I would need the support of a technical person to be able to use this system. & 1.83 & 2.58 \\
  Q5 & I found the various functions in this system were well integrated. & 4.00 & 2.58 \\
  Q6 & I thought there was too much inconsistency in this system. & 1.92 & 2.83 \\
  Q7 & I would imagine that most people would learn to use this system very quickly. & 3.83 & 3.00 \\
  Q8 & I found the system very cumbersome to use. & 1.92 & 3.08 \\
  Q9 & I felt very confident using the system. & 3.92 & 2.50 \\
  Q10 & I needed to learn a lot of things before I could get going with this system. & 2.42 & 3.00 \\
  \bottomrule
  \end{tabularx}
\end{table}

\begin{table}[h]
  \caption{Complete statistical comparisons between \name{} and the baseline across all 12 paired participants. Holm--Bonferroni corrections were applied separately within the three-test Part 1 task-performance family and the nine-test questionnaire family covering B1--B8 and SUS, while Part 2 open-ended reconfiguration was evaluated as a single test. Effect sizes are matched-pairs rank-biserial correlation $r$ for Wilcoxon signed-rank tests and Cohen's $d_z$ for the paired t-test, computed as \name{} minus baseline. Confidence intervals are 10,000-resample percentile bootstrap 95\% intervals of the mean paired difference.}
  \label{tab:supp-stats}
  \footnotesize\setlength{\tabcolsep}{4pt}
  \begin{tabular}{@{}lccccccc@{}}
  \toprule
  Measure & \name{} & Baseline & Test & Raw $p$ & Holm $p$ & Effect Size & 95\% CI (Mean Diff.) \\
  \midrule
  \multicolumn{8}{l}{\textbf{Part 1 task performance (Holm--Bonferroni over 3 tests)}} \\
  Configuration-level accuracy & $0.94$ & $0.69$ & $W = 0.0$ & $0.0139$ & $0.0139$ & $r = 1.00$ & $[0.11, 0.39]$ \\
  Total completion time (min) & $5.00$ & $9.17$ & $t(11) = -18.18$ & $< 0.0001$ & $< 0.0001$ & $d_z = -5.25$ & $[-4.60, -3.73]$ \\
  Executions per change & $0.81$ & $2.53$ & $W = 0.0$ & $0.0005$ & $0.0010$ & $r = -1.00$ & $[-1.86, -1.58]$ \\
  \midrule
  \multicolumn{8}{l}{\textbf{Questionnaire comparisons (Holm--Bonferroni over 9 tests)}} \\
  B1 (express change) & $4.33$ & $3.50$ & $W = 4.5$ & $0.0129$ & $0.0259$ & $r = 0.84$ & $[0.33, 1.25]$ \\
  B2 (exact change) & $4.33$ & $2.92$ & $W = 0.0$ & $0.0026$ & $0.0128$ & $r = 1.00$ & $[1.08, 1.75]$ \\
  B3 (less mental effort) & $4.33$ & $2.75$ & $W = 0.0$ & $0.0027$ & $0.0128$ & $r = 1.00$ & $[1.17, 2.00]$ \\
  B4 (turn item into change) & $4.33$ & $2.75$ & $W = 0.0$ & $0.0005$ & $0.0044$ & $r = 1.00$ & $[1.33, 1.83]$ \\
  B5 (know coverage before execution) & $4.75$ & $1.67$ & $W = 0.0$ & $0.0005$ & $0.0044$ & $r = 1.00$ & $[2.83, 3.33]$ \\
  B6 (confident in agent behavior) & $4.25$ & $2.75$ & $W = 0.0$ & $0.0028$ & $0.0128$ & $r = 1.00$ & $[1.08, 1.92]$ \\
  B7 (see where to correct) & $4.75$ & $1.83$ & $W = 0.0$ & $0.0005$ & $0.0044$ & $r = 1.00$ & $[2.67, 3.17]$ \\
  B8 (apply across agents) & $4.75$ & $1.58$ & $W = 0.0$ & $0.0005$ & $0.0044$ & $r = 1.00$ & $[2.83, 3.50]$ \\
  Composite SUS score & $74.17$ & $47.50$ & $W = 9.0$ & $0.0161$ & $0.0259$ & $r = 0.77$ & $[9.79, 41.88]$ \\
  \midrule
  \multicolumn{8}{l}{\textbf{Part 2 open-ended reconfiguration (single test)}} \\
  Changes per participant & $3.58$ & $1.75$ & $W = 0.0$ & $0.0029$ & $0.0029$ & $r = 1.00$ & $[1.33, 2.33]$ \\
  \bottomrule
  \end{tabular}
\end{table}

\section{Comparison with Existing Agent Tools}
\label{sec:supp-baseline}

\autoref{tab:supp-baseline} compares the configuration features of commercial agent tools named by our formative study participants (ChatGPT Tasks, Manus, and OpenClaw) with our controlled baseline and \name{}.
The baseline provides the prompt-based configuration capabilities of those commercial tools (including natural-language prompt revision with difference review and a side-by-side view of the monitored page) while holding the LLM, static snapshots, execution pipeline, and interaction logging identical to \name{}.

\begin{table}[h]
  \caption{Feature comparison between commercial monitoring agent tools, our controlled baseline, and \name{}.}
  \label{tab:supp-baseline}
  \small
  \begin{tabularx}{\linewidth}{X c c c c c}
  \toprule
  Feature & ChatGPT Tasks & Manus & OpenClaw & Baseline & \name{} \\
  \midrule
  Free-form prompt configuration & Yes & Yes & Yes & Yes & Structured PAS \\
  NL revision with diff review & Partial & Partial & No & Yes & Yes \\
  Scheduled periodic execution & Yes & Yes & Yes & Yes & Yes \\
  Side-by-side page view during configuration & No & No & No & Yes & Yes \\
  Page-item reconfiguration (Smart Actions) & No & No & No & No & Yes \\
  Pre-execution coverage preview (Coverage Lens) & No & No & No & No & Yes \\
  Source-adapted cross-agent propagation & No & No & No & No & Yes \\
  Controlled snapshots, shared LLM, and logging & No & No & No & Yes & Yes \\
  \bottomrule
  \end{tabularx}
\end{table}

\section{Execution-Level Replay Accuracy}
\label{sec:supp-replay}

\autoref{tab:supp-replay} reports the execution-level accuracy obtained by replaying all 72 final multi-agent configurations from Part~1 of the user study, spanning 12 participants, two conditions, and three predefined changes, with three source-specific agents per configuration.
Each configuration was re-executed offline on the corresponding saved earlier snapshots across three independent trials to account for LLM variability.
Collected items were evaluated against ground-truth item sets labeled in advance by two authors independently, and for the \textit{schema} change, field-extraction accuracy measured the proportion of target fields correctly extracted across the covered items.

\begin{table}[h]
  \caption{Execution-level replay accuracy of all 72 final multi-agent configurations over three independent trials, reported as mean $\pm$ SD across participants, with trial-to-trial SD remaining below $0.03$ in all metrics and conditions. Wilcoxon signed-rank tests were adjusted with Holm--Bonferroni corrections across the four replay metrics, with matched-pairs rank-biserial effect size $r$ and 10,000-resample percentile bootstrap 95\% confidence intervals of the mean paired difference.}
  \label{tab:supp-replay}
  \small
  \begin{tabular}{@{}lccccccc@{}}
  \toprule
  Metric & \name{} & Baseline & Test & Raw $p$ & Holm $p$ & Effect Size & 95\% CI (Mean Diff.) \\
  \midrule
  Item-collection Precision & $0.94 \pm 0.05$ & $0.79 \pm 0.14$ & $W = 6.5$ & $0.0073$ & $0.0146$ & $r = 0.83$ & $[0.07, 0.24]$ \\
  Item-collection Recall & $0.89 \pm 0.08$ & $0.71 \pm 0.17$ & $W = 1.0$ & $0.0010$ & $0.0039$ & $r = 0.97$ & $[0.09, 0.29]$ \\
  Item-collection F1 & $0.91 \pm 0.06$ & $0.74 \pm 0.14$ & $W = 2.0$ & $0.0015$ & $0.0044$ & $r = 0.95$ & $[0.09, 0.26]$ \\
  \textit{Schema} Field-Extraction Accuracy & $0.90 \pm 0.11$ & $0.69 \pm 0.21$ & $W = 2.5$ & $0.0177$ & $0.0177$ & $r = 0.89$ & $[0.09, 0.33]$ \\
  \bottomrule
  \end{tabular}
\end{table}

\end{document}